\pdfoutput=1
\documentclass[aps,pra,reprint,groupedaddress,nofootinbib,longbibliography]{revtex4-2}

\usepackage{amsmath,amssymb,bm}
\usepackage{graphicx}
\usepackage{dcolumn}
\usepackage{booktabs}
\usepackage{xcolor}
\usepackage{microtype}
\usepackage{hyperref}
\hypersetup{hidelinks}

\graphicspath{{figures/}}

\newcommand{\ket}[1]{\lvert #1\rangle}
\newcommand{\bra}[1]{\langle #1\rvert}

\newcommand{\Tr}{\operatorname{Tr}}
\newcommand{\vect}[1]{\lvert #1\rangle\!\rangle}
\newcommand{\hs}[2]{\langle\!\langle #1\vert #2\rangle\!\rangle}
\newcommand{\Lio}{\mathcal{L}}
\newcommand{\Diss}{\mathcal{D}}
\newcommand{\norm}[1]{\left\lVert #1\right\rVert}

\begin{document}

\title{Quantum strong Mpemba effect across Liouvillian exceptional points in the anisotropic Rabi model with two-photon relaxation}

\author{Qing-Feng Gong}
\author{Qi-Yue Shen}
\author{Zi-Cheng Liu}
\author{Zi-Min Li}
\email{zimin.li@csu.edu.cn}
\affiliation{Institute of Quantum Physics, Hunan Key Laboratory of Nanophotonics and Devices, Hunan Key Laboratory of Super-Microstructure and Ultrafast Process, School of Physics, Central South University, Changsha 410083, China}

\date{December 17, 2026}

\begin{abstract}
If a quantum state does not excite the slowest decay mode, it can relax exponentially faster than a state initially closer to stationarity.
This is the quantum strong Mpemba effect.
At a Liouvillian exceptional point (LEP), however, two slow eigenoperators coalesce, and suppressing a single mode no longer suffices.
We develop a scheme to sustain this effect across two LEPs in the positive-parity sector of the anisotropic Rabi model with two-photon loss.
Increasing loss sweeps the two lowest bare states of this sector through an effective resonance, suppressing and then restoring oscillations of the slow modes at successive LEPs.
Although each coalescence leaves only one eigenoperator and introduces time-weighted decay, the two-dimensional slow subspace stays isolated and varies smoothly with loss.
Setting the initial spectral projection onto this subspace to zero gives a single rule for continuously tuning the relative weight and phase of these two bare states.
This preparation accelerates long-time relaxation, yet a higher asymptotic rate does not guarantee reaching a finite target trace distance first.
Between the LEPs, a state that suppresses only the slowest mode can reach intermediate targets before one that suppresses both slow modes.
The surviving second mode partially cancels the third and lowers the trace distance until the second mode dominates.
These results establish a unified subspace criterion for fast relaxation across LEPs and guide state preparation for relaxation to a prescribed precision.
\end{abstract}

\maketitle

\section{Introduction}
\label{sec:introduction}

In the classical Mpemba effect, initially hotter water can freeze sooner than initially colder water.
In open quantum systems, the analogous quantum Mpemba effect occurs when a state initially farther from the steady state overtakes a closer one in trace distance.
Under Markovian dynamics, the Liouvillian fixes the decay rates, whereas the initial state sets the amplitude of each decay mode.
When a single mode decays most slowly, the farther state can overtake the closer one by exciting this mode more weakly.
If both states excite this mode, they share the same asymptotic decay rate, and any resulting Mpemba effect is weak.
If only the closer state excites it, the farther state relaxes exponentially faster at long times.
This is the quantum strong Mpemba effect~\cite{Carollo2021StrongQME,Zhang2025StrongQME}.
Recent schemes control initial mode amplitudes by suppressing slow coherences, applying unitary transformations, or steering the system before relaxation~\cite{Moroder2024Thermodynamics,Caldas2026,Hong2026GeometricSteering}.

Depending on the dissipation strength, the two slowest modes can decay at distinct rates or oscillate with a common decay rate.
At the Liouvillian exceptional point (LEP) separating these two regimes, the two eigenoperators coalesce~\cite{Minganti2019LEP,Ou2021RabiEP}, much as eigenstates merge at an exceptional point of a non-Hermitian Hamiltonian~\cite{Lu2023PTRabi}.
Tuning the dissipation to an LEP can itself accelerate relaxation~\cite{Zhou2023LEPRelaxation}.
The strong Mpemba effect, however, compares two initial states at the same dissipation strength.
When the rates differ, suppressing the slower mode requires setting one real amplitude to zero.
On the oscillatory side, the two amplitudes are complex conjugates, and suppressing the pair requires both the real and imaginary parts of one amplitude to vanish.
In a trapped-ion experiment, a slow contribution survived on the oscillatory side of an LEP~\cite{Zhang2025StrongQME}.
The initially farther state still overtook the closer one, yet their asymptotic decay rates were equal.
How should the initial state vary with dissipation to sustain the strong Mpemba effect across an LEP?

To address this question, we study the anisotropic Rabi model with parity-preserving two-photon loss~\cite{Li2024ARM2ph,Malekakhlagh2019QRM2ph}.
In the positive-parity sector, the two slowest modes coalesce twice as the loss increases.
To understand these two transitions, we consider the three lowest bare states in this sector.
The two lowest, an excited qubit with no photons and a ground-state qubit with one photon, cannot emit a photon pair directly.
The counter-rotating interaction couples the one-photon state to a lossy two-photon state.
This coupling lowers the energy of the one-photon state and induces effective damping.
At weak loss, the shift reverses the bare level ordering, placing the one-photon level below the zero-photon level.
Increasing the loss broadens the two-photon level and weakens this downward shift.
As the two lowest levels approach resonance, effective damping suppresses oscillations of the slow pair at the first LEP.
Beyond resonance, the growing effective detuning restores oscillations at the second LEP even as the effective damping increases.

At each LEP, only one independent eigenoperator survives, yet the slow decay contains both an exponential and the same exponential multiplied by time~\cite{Minganti2019LEP,Khandelwal2021LEP}.
Removing only the time-weighted term therefore leaves the decay rate unchanged.
The slow subspace remains two-dimensional and isolated from faster modes as it varies smoothly through both LEPs.
The entire slow contribution vanishes when the initial deviation from stationarity has zero spectral projection onto this subspace.
This condition gives two real constraints, which we satisfy by adjusting the relative weight and phase of the two lowest bare states.
The solutions form two continuous branches over the sampled loss range.
At every sampled loss, the state on one branch starts farther from stationarity than a fixed reference and relaxes exponentially faster.

Between the LEPs, the slow modes have distinct decay rates, and suppressing the slowest alone already increases the asymptotic rate.
We compare two states that both exhibit the strong effect relative to this same reference.
One suppresses only the slowest mode, whereas the other suppresses both and decays faster at long times.
At finite times, several modes can contribute, and the trace distances of the two states may cross twice.
Earlier work on the multiple Mpemba effect found double crossings in populations and mean energies under purely exponential relaxation~\cite{Chatterjee2024MultipleQME} and in monotonically decreasing trace distances~\cite{Xia2026MultiMpemba}.
For our two preparations, does the state suppressing both slow modes necessarily reach a prescribed trace distance first?

At a fixed loss between the LEPs, we identify a state that retains the second mode and starts farther from stationarity than the state suppressing both slow modes.
Despite its slower asymptotic decay, it reaches a range of target distances first.
The second and third modes partially cancel in the deviation from stationarity, giving this state a temporary lead between two crossings of the trace distances.
At the first LEP, we find a similar cancellation between the third mode and the residual slow exponential after eliminating the time-weighted term.
Tracking the slow subspace thus tells us how to sustain exponential acceleration across both LEPs.
For a prescribed precision, the choice of initial state also depends on whether the remaining modes partially cancel.

\section{Model, parity, and initial states}
\label{sec:model}

\begin{figure}[t]
  \centering
  \includegraphics[width=3.38in]{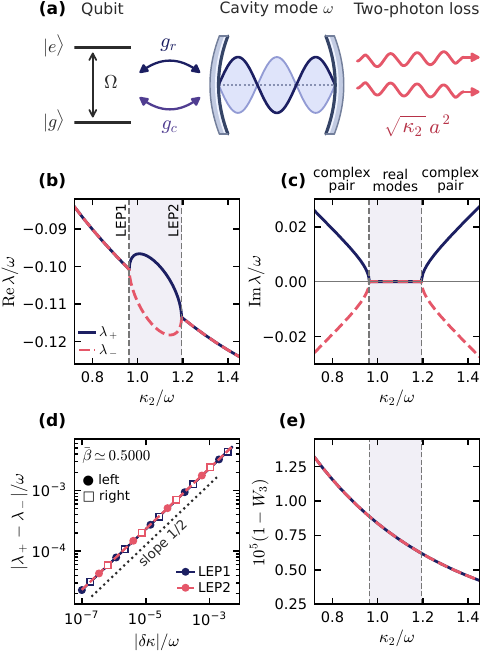}
  \caption{Two second-order LEPs of the full positive-parity
  Liouvillian. (a) The qubit couples to the cavity via rotating ($g_r$, blue) and counter-rotating ($g_c$, purple) terms. The two red arrows represent one loss event with jump operator $\sqrt{\kappa_2}a^2$.
  (b,c) Real and imaginary parts of the two slowest decay eigenvalues at $N_{\rm cut}=10$.
  In (b,c,e), the blue solid and red dashed curves denote $\lambda_+$ and $\lambda_-$ or their respective modes. Vertical lines mark the LEPs and shading indicates two real eigenvalues.
  (d) Eigenvalue splitting at a distance $|\delta\kappa|=|\kappa_2-\kappa_{E\ell}|$ from LEP $\ell$ ($\ell=1,2$).
  Blue solid and red dashed curves correspond to LEP1 and LEP2. Circles and squares denote losses below and above each LEP, respectively.
  The dotted line has slope $1/2$, and $\bar\beta$ is the mean of the four fitted exponents.
  (e) The fraction $1-W_3$ of each slow right eigenoperator's squared Frobenius norm outside the three-state subspace, multiplied by $10^5$. The curves nearly coincide.
  Parameters are
  $\Omega/\omega=0.8$,
  $g_r/\omega=0.02$, and $g_c/\omega=0.5$.}
  \label{fig:full-leps}
\end{figure}

We consider the anisotropic quantum Rabi model subject to Markovian two-photon
loss~\cite{Malekakhlagh2019QRM2ph,Li2024ARM2ph} [Fig.~\ref{fig:full-leps}(a)].
With $\hbar=1$, its Hamiltonian is
\begin{equation}
  H=\omega a^\dagger a+\frac{\Omega}{2}\sigma_z
  +g_r(a\sigma_+ + a^\dagger\sigma_-)
  +g_c(a^\dagger\sigma_+ + a\sigma_-),
  \label{eq:arm-hamiltonian}
\end{equation}
where $a$ annihilates a cavity photon of frequency $\omega$ and $\Omega$ is the qubit splitting.
The Pauli matrix $\sigma_z$ has eigenstates $\ket e$ and $\ket g$ with eigenvalues $+1$ and $-1$, respectively, and $\sigma_\pm$ raise and lower the qubit.
The rotating and counter-rotating couplings have independent strengths $g_r$ and $g_c$~\cite{Xie2014ARM,Li2026ChaosARM}.

The density operator obeys the Gorini--Kossakowski--Sudarshan--Lindblad
equation~\cite{Lindblad1976,Gorini1976} with two-photon-loss rate $\kappa_2$,
\begin{equation}
  \dot\rho=\Lio\rho=-i[H,\rho]+\kappa_2\Diss[a^2]\rho,
  \label{eq:master-equation}
\end{equation}
where the dissipator for a jump operator $J$ is
\begin{equation}
  \Diss[J]\rho=J\rho J^\dagger
  -\frac{1}{2}\left\{J^\dagger J,\rho\right\}.
  \label{eq:dissipator}
\end{equation}
The jump operator $a^2$ models an engineered reservoir that removes pairs of bare cavity photons~\cite{Leghtas2015TwoPhotonLoss}.
We retain this bare-mode dissipator even at strong light--matter coupling and include no thermal bath for the dressed transitions of $H$.
Coherent evolution and two-photon loss then govern the stationary states of the system.

\begin{samepage}
The dynamics conserves the total parity
\begin{equation}
  P=\sigma_z(-1)^{a^\dagger a}
  \label{eq:total-parity}
\end{equation}
because $[H,P]=[a^2,P]=0$.
\end{samepage}
The two parity sectors therefore evolve independently~\cite{Buca2012StrongSymmetry}.
Writing $\ket{e,n}$ and $\ket{g,n}$ for the bare qubit--cavity states with $n$ photons, we obtain
$\{\ket{e,0},\ket{g,1},\ket{e,2},\ldots\}$ in the positive sector and
$\{\ket{g,0},\ket{e,1},\ket{g,2},\ldots\}$ in the negative sector.
Since the weight of each sector is conserved, states with different weights cannot approach the same stationary state.
We therefore compare initial states within the positive sector at fixed $\kappa_2$.
For the losses and photon cutoffs sampled here, the positive-parity Liouvillian $\Lio_+$ has a unique stationary state $\rho_{\rm ss}$ and all other modes decay (Appendix~\ref{sec:sup-conventions}).

For $0<\Omega<\omega$, the two lowest bare states in this sector are $\ket{e,0}$ and $\ket{g,1}$.
Both are dark under the two-photon jump because neither contains a photon pair.
The counter-rotating interaction couples $\ket{g,1}$ to the lossy state $\ket{e,2}$, from which two-photon emission returns population to $\ket{e,0}$.
We choose $g_c$ large enough that this interaction shifts $\ket{g,1}$ downward by more than the bare spacing $\omega-\Omega$ at weak loss.
The much weaker rotating interaction mixes the two dark states and couples $\ket{e,2}$ only weakly to $\ket{g,3}$ (Sec.~\ref{subsec:mechanism}).
Measuring frequencies and decay rates in units of $\omega$, we use $\Omega/\omega=0.8$, $g_r/\omega=0.02$, and $g_c/\omega=0.5$ throughout the main text.

To control the slow relaxation, we prepare an initial state as a superposition of these two dark states with adjustable weight and relative phase,
\begin{equation}
  \ket{\psi(\theta,\phi)}=
  \cos\theta\ket{e,0}+e^{i\phi}\sin\theta\ket{g,1},
  \label{eq:preparation-state}
\end{equation}
where $0\leq\theta\leq\pi/2$ and $0\leq\phi<2\pi$.
The density operator of this state takes the form
\begin{equation}
 \rho(\bm r)=B_0+\sum_{\mu=x,y,z}r_\mu B_\mu,
 \label{eq:preparation-bloch}
\end{equation}
where the unit Bloch vector is
\begin{equation*}
 \bm r=(\sin 2\theta\cos\phi,\,\sin 2\theta\sin\phi,\,\cos 2\theta).
\end{equation*}
In the ordered basis $(\ket{e,0},\ket{g,1})$, $2B_0$ is the identity and $2B_x$, $2B_y$, $2B_z$ are the Pauli matrices.
All other matrix elements in the positive-parity sector vanish (Appendix~\ref{sec:sup-sphere}).
Thus $r_z$ gives the population of $\ket{e,0}$ minus that of $\ket{g,1}$, whereas $r_x$ and $r_y$ specify the two quadratures of their coherence.
Only the initial preparation is restricted to these two levels.
For the subsequent evolution, however, we retain the full positive-parity block with photon numbers $0,\ldots,N_{\rm cut}-1$, where $N_{\rm cut}$ is the photon cutoff (see Appendix~\ref{sec:sup-lep} for convergence tests).

\section{Suppression and recovery of oscillations in the slow modes}
\label{sec:spectrum}

\subsection{Two exceptional points in~the~positive-parity~sector}

\begin{samepage}
To see which modes an initial state must avoid exciting, we first identify the slowest decays of $\Lio_+$.
For each nonzero eigenvalue $\lambda$, $-\operatorname{Re}\lambda$ gives the decay rate and $|\operatorname{Im}\lambda|$ the oscillation frequency.
We follow the two nonzero eigenvalues $\lambda_\pm$ with the largest real parts.
For two distinct real eigenvalues we take $\lambda_+>\lambda_-$, and for a conjugate pair we take $\operatorname{Im}\lambda_+>0$.
\par\end{samepage}

\begin{figure}[t]
 \centering
 \includegraphics[width=3.38in]{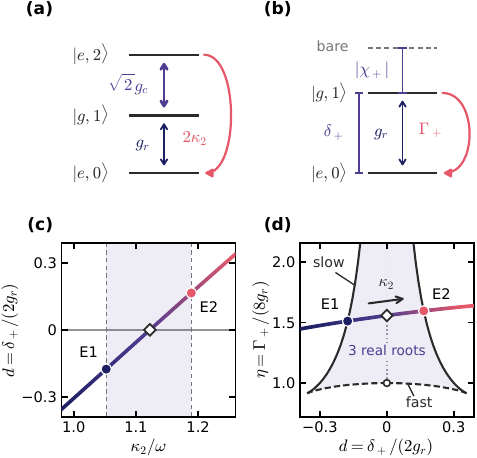}
 \caption{How two-photon loss tunes the effective doublet through resonance for the parameters of Fig.~\ref{fig:full-leps}.
 (a) Three-state truncation in the positive sector, showing rotating (blue) and counter-rotating (purple) couplings and two-photon loss (red).
 (b) Eliminating $\ket{e,2}$ shifts $\ket{g,1}$ down by $|\chi_+|$ from the dashed bare level. The effective jump takes $\ket{g,1}$ to $\ket{e,0}$ at rate $\Gamma_+$. Here $\delta_+>0$. Level spacings in (a,b) are schematic.
 (c) Scaled detuning $d=\delta_+/(2g_r)$ versus loss.
 (d) Scaled damping $\eta$ versus scaled detuning $d$, with the arrow indicating increasing loss. Solid and dashed curves mark coalescence of the slow and fast pairs, respectively. The open circle marks the fast-pair threshold at resonance.
 In (c,d), the loss-sweep trajectory changes from blue to red as loss increases. Shading marks the region with three real relaxation eigenvalues. Diamonds mark $\delta_+=0$ and filled circles mark the two LEPs (E1 and E2) of the second-order effective model (Table~\ref{tab:sup-reduced-leps}).}
 \label{fig:mechanism}
\end{figure}

With increasing loss, the imaginary parts of $\lambda_\pm$ vanish and then reappear [Fig.~\ref{fig:full-leps}(c)].
Between these two transitions, the modes decay without oscillating and at different rates [shaded region in Figs.~\ref{fig:full-leps}(b) and \ref{fig:full-leps}(c)].
We denote the loss and common eigenvalue at LEP~$\ell$ ($\ell=1,2$) by~$\kappa_{E\ell}$ and~$\lambda_{E\ell}$, respectively.

For $N_{\rm cut}=10$ we find
\begin{alignat}{2}
  \frac{\kappa_{E1}}{\omega}&=0.962748,
  &\qquad \frac{\lambda_{E1}}{\omega}&=-0.100790,
  \label{eq:lep1-location}\\
  \frac{\kappa_{E2}}{\omega}&=1.194110,
  &\qquad \frac{\lambda_{E2}}{\omega}&=-0.113518.
  \label{eq:lep2-location}
\end{alignat}

Near each coalescence, the splitting $|\lambda_+-\lambda_-|$ scales as $|\delta\kappa|^{1/2}$, where $\delta\kappa=\kappa_2-\kappa_{E\ell}$.
Power-law fits on both sides of the two LEPs give a mean exponent $\bar\beta=0.499997$ [Fig.~\ref{fig:full-leps}(d)].
At each coalescence, only one independent eigenoperator survives, forming a length-two Jordan chain with a generalized eigenoperator.
Together, these properties identify both coalescences as second-order LEPs~\cite{Minganti2019LEP} (Appendix~\ref{sec:sup-lep}).

\subsection{A loss-induced sweep through resonance}
\label{subsec:mechanism}

\begin{table}[tbp]\small
 \setlength{\abovecaptionskip}{3pt}
 \caption{Values of $\kappa_2/\omega$ at which the two slowest modes coalesce for the parameters of Fig.~\ref{fig:full-leps}. Parentheses give absolute relative errors with respect to the full positive-parity block at $N_{\rm cut}=10$.}
 \label{tab:sup-reduced-leps}
 \begin{ruledtabular}
 \setlength{\tabcolsep}{3pt}
 \begin{tabular}{@{}l@{\hspace{5pt}}c@{\hspace{6pt}}c@{}}
 Model & First & Second\\
 \hline
 Full positive sector & 0.962748 & 1.194110\\
 Three-state truncation & 0.958105 (0.48\%) & 1.205449 (0.95\%)\\
 Second-order doublet & 1.052209 (9.29\%) & 1.189083 (0.42\%)
 \end{tabular}
 \end{ruledtabular}
 \vspace{3pt}
\end{table}

Why do oscillations return as the loss grows stronger?
To identify the states responsible for this behavior, we project each slow right eigenoperator onto the three lowest bare states.
The projection retains a fraction $W_3$ of its squared Frobenius norm (Appendix~\ref{sec:sup-three-state}).
For both modes, $1-W_3$ stays below $1.32\times10^{-5}$ over the loss range shown in Fig.~\ref{fig:full-leps}(e).
The coupling from $\ket{e,2}$ to $\ket{g,3}$ is $\sqrt{3}g_r\simeq0.0346\omega$, about one twentieth of the coupling $\sqrt{2}g_c$ between $\ket{g,1}$ and $\ket{e,2}$.
We therefore truncate the model to the three lowest bare states [Fig.~\ref{fig:mechanism}(a)].

In the ordered basis $\ket0=\ket{e,0}$,\, $\ket1=\ket{g,1}$,\, \mbox{$\ket B=\ket{e,2}$}, the projected Hamiltonian is
\begin{subequations}
 \label{eq:three-state-model}
 \begin{equation}
 H_3=\begin{pmatrix}
 \Omega/2 & g_r & 0\\
 g_r & \omega-\Omega/2 & \sqrt2 g_c\\
 0 & \sqrt2 g_c & 2\omega+\Omega/2
 \end{pmatrix}.
 \label{eq:three-state-hamiltonian}
 \end{equation}
The weak rotating coupling mixes the two dark states.
The stronger counter-rotating coupling connects $\ket1$ to the bright state $\ket B$.
Projecting the two-photon jump operator $a^2$ onto this subspace gives
 \begin{equation}
 J_3=\sqrt{2}\ket0\bra B.
 \label{eq:three-state-jump}
 \end{equation}
\end{subequations}
Two-photon loss thus returns population from $\ket B$ to $\ket0$ at rate $2\kappa_2$.
We test this truncation by locating the two LEPs independently in the three-state model.
Both loss values agree with the full positive-parity calculation to within $1\%$ (Table~\ref{tab:sup-reduced-leps}).

To see how loss changes the dynamics within the dark doublet, we eliminate the bright state $\ket B$.
Its detuning from $\ket1$ is $\Delta_+=\omega+\Omega$, and its amplitude decays at rate $\kappa_2$ in the absence of jumps.
To second order in the coupling to $\ket B$, the energy shift $\chi_+$ of $\ket1$ and its effective decay rate $\Gamma_+$ follow from
\begin{equation}
 \chi_+-i\frac{\Gamma_+}{2}=-\frac{2g_c^2}{\Delta_+-i\kappa_2}.
 \label{eq:response}
\end{equation}
The effective jump returns population from $\ket1$ to $\ket0$ at rate $\Gamma_+$ [Fig.~\ref{fig:mechanism}(b) and Appendix~\ref{sec:sup-elimination}].

At weak loss the downward shift exceeds the bare spacing $\omega-\Omega$, placing $\ket1$ below $\ket0$ in the effective Hamiltonian.
Increasing $\kappa_2$ broadens $\ket B$ and weakens the shift.
The effective detuning $\delta_+=\omega-\Omega+\chi_+$ therefore changes from negative to positive at $\kappa_2/\omega\simeq1.1225$ [Fig.~\ref{fig:mechanism}(c)].
Here resonance means equal diagonal energies of the effective Hamiltonian, whose eigenvalues remain separated by $2g_r$ because of the rotating coupling.
Even when the diagonal energies reverse order, the loss of a photon pair from $\ket B$ still returns the system to $\ket0$.
The effective jump therefore takes $\ket1$ to $\ket0$ on both sides of resonance.

\begin{figure}[t]
 \centering
 \includegraphics[width=3.38in]{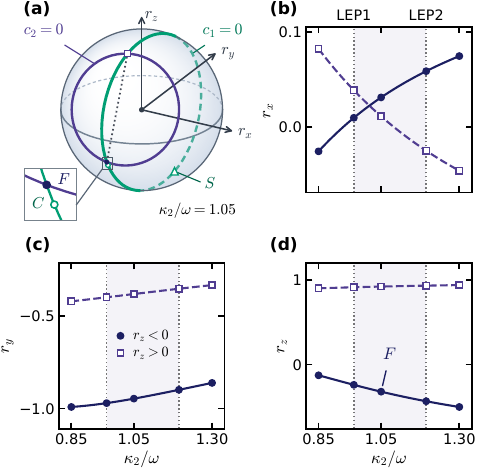}
 \caption{Pure states that suppress one or both slow modes.
 (a) At $\kappa_2/\omega=1.05$, the initial amplitude of the slowest mode vanishes on the green circle ($c_1=0$) and that of the second mode on the purple circle ($c_2=0$). Solid arcs face the viewer and dashed arcs lie on the far side. The dotted chord joins the two intersections on the near hemisphere.
 $S$ (triangle) and $C$ (open circle, Sec.~\ref{sec:dynamics}) suppress only the first mode. $F$ (filled circle) suppresses both. The inset magnifies the region around $C$ and $F$ by a factor of 6.5. Their Bloch vectors differ by $2.9^\circ$.
 \mbox{(b--d)} Bloch components of the two states that eliminate the entire slow contribution at 44 sampled losses. The blue solid branch ($r_z<0$, filled circles) contains $F$. The purple dashed branch ($r_z>0$, open squares) gives the other solution. Both sets of markers indicate the five losses used in Figs.~\ref{fig:regime-dynamics} and \ref{fig:jordan-dynamics}. The slow eigenvalues are real in the shaded interval between the LEPs (vertical lines). Parameters and cutoff as in Fig.~\ref{fig:full-leps}.}
 \label{fig:continuous-preparation}
\end{figure}

Figure~\ref{fig:mechanism}(d) plots the scaled damping $\eta=\Gamma_+/(8g_r)$ against the scaled detuning $d=\delta_+/(2g_r)$.
As $\kappa_2$ increases, the trajectory crosses the slow-mode coalescence boundary (solid curve) twice, at the two LEPs of the second-order effective model.
At negative detuning (E1), the system enters the region where all three relaxation eigenvalues of the effective doublet are real, and it leaves at positive detuning (E2).
At resonance, $\eta\simeq1.56$ lies above the lower dashed boundary, which reaches $\eta=1$ at \mbox{$d=0$} and marks the coalescence of the two faster modes (Appendix~\ref{sec:sup-elimination}).
Beyond resonance the growing detuning restores oscillations while $\Gamma_+$ is still increasing toward its maximum at $\kappa_2=\Delta_+=1.8\omega$.

The effective doublet explains why oscillations return, although it overestimates the loss at the first LEP by $9.3\%$.
We use the full positive-parity Liouvillian for all preparations and trajectories.

Changing parity interchanges the roles of the two couplings.
In the negative sector, $g_c$ mixes the two jump-dark states $\ket{g,0}$ and $\ket{e,1}$, and the weaker coupling $\sqrt2g_r$ connects $\ket{e,1}$ to the bright state $\ket{g,2}$.
Consistent with this weak coupling to the bright state, the leading pair remains weakly damped and oscillatory on the sampled interval $0.85\leq\kappa_2/\omega\leq1.30$ (Appendix~\ref{sec:sup-lep}).
We now return to the positive sector to determine how the two coalescences affect state preparation.

\section{Initial-state control across the exceptional points}
\label{sec:mpemba}

\subsection{Slow-mode cancellation away~from~exceptional~points}

Changing the initial state at fixed loss changes the amplitudes of the decay modes while leaving their rates unchanged.
We first ask which superpositions in Eq.~\eqref{eq:preparation-state} suppress the slowest decay on either side of each LEP.

Away from the LEPs, we order the nonstationary eigenvalues by decreasing real part and write $\gamma_j=-\operatorname{Re}\lambda_j$.
We take $(\lambda_1,\lambda_2)=(\lambda_+,\lambda_-)$ following Sec.~\ref{sec:spectrum}.
For a diagonalizable $\Lio_+$, the right and left eigenoperators satisfy $\Lio_+ R_j=\lambda_j R_j$ and $\Lio_+^\dagger L_j=\lambda_j^* L_j$.
With $\Tr(L_j^\dagger R_k)=\delta_{jk}$, we expand the deviation from stationarity as
\begin{equation}
 \delta\rho(t)\equiv\rho(t)-\rho_{\rm ss}
 =\sum_{j\geq1}c_j e^{\lambda_jt}R_j,
 \label{eq:modal-expansion}
\end{equation}
where the initial amplitude of mode $j$ is
\begin{equation}
 c_j=\Tr[L_j^\dagger\delta\rho(0)].
 \label{eq:modal-coefficient}
\end{equation}
The left eigenoperator $L_j$ thus determines which initial states suppress mode $j$.
Substituting Eq.~\eqref{eq:preparation-bloch} into Eq.~\eqref{eq:modal-coefficient} gives a constant offset $q_{j0}$ and a term linear in the Bloch vector $\bm r$ (Appendix~\ref{sec:sup-sphere}),
\begin{equation}
 c_j(\bm r)=q_{j0}+\bm q_j\cdot\bm r,\qquad |\bm r|=1.
 \label{eq:real-slow-affine}
\end{equation}

Between the LEPs the slow eigenvalues are real and distinct.
Since $\Lio_+$ and its adjoint preserve Hermiticity, we can choose $L_1$ and $L_2$ to be Hermitian.
The amplitudes $c_1$ and $c_2$ are then real, and each cancellation condition defines a plane.
At $\kappa_2/\omega=1.05$, the plane $c_1=0$ cuts the unit sphere along the green circle in Fig.~\ref{fig:continuous-preparation}(a).
Moving along this circle changes the other amplitudes without exciting the slowest mode.
Only the two intersections with the purple circle $c_2=0$ suppress both modes.

In the oscillatory regimes, we can choose the two slow left eigenoperators as adjoints of one another.
Hermiticity of $\delta\rho(0)$ then fixes $c_2=c_1^*$.
Eliminating either mode removes both and imposes two real conditions, $\operatorname{Re}c_1=\operatorname{Im}c_1=0$.
At the sampled oscillatory losses, these conditions again select two pure states.
Only between the LEPs can we suppress the slowest mode while varying the second amplitude.

\begin{figure}[t]
 \centering
 \includegraphics[width=3.38in]{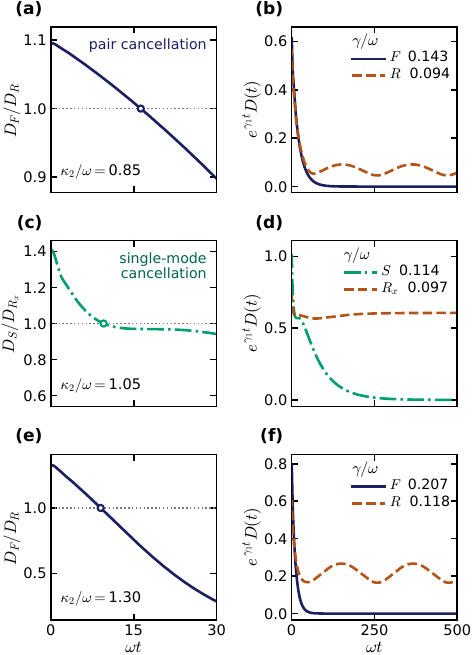}
 \caption{Strong Mpemba relaxation away from the LEPs.
 Rows correspond to $\kappa_2/\omega=0.85,1.05,1.30$ with the parameters and cutoff of Fig.~\ref{fig:full-leps}.
 (a,c,e) Distance ratios $D_F/D_R$ (blue solid, outer rows) and $D_S/D_{R_x}$ (green dash-dotted, middle row). Circles mark the first crossings of unity.
 (b,d,f) Trace distances multiplied by $e^{\gamma_1 t}$ for the slowest rate $\gamma_1$ in each row. The orange dashed curves show the references $R$ along $-y$ and $R_x$ along $-x$.
 Legends give the asymptotic decay rates $\gamma/\omega$ of the unrescaled trace distances.}
 \label{fig:regime-dynamics}
\end{figure}

\begin{samepage}
Can a state that suppresses the slowest decay overtake a reference initially closer to stationarity?
For each state $X$, we follow the trace distance to the steady state,
\begin{equation}
 D_X(t)=\frac{1}{2}\norm{\delta\rho_X(t)}_1,\quad \norm{A}_1=\Tr\sqrt{A^\dagger A}.
 \label{eq:trace-distance}
\end{equation}
\end{samepage}

Figure~\ref{fig:regime-dynamics} shows three examples at $\kappa_2/\omega=0.85$, $1.05$, and $1.30$.
At each loss we choose the state farthest from stationarity among the superpositions in Eq.~\eqref{eq:preparation-state} that suppress the slowest decay.
For a fixed reference $R$, this maximizes the initial difference \mbox{$D_X(0)-D_R(0)$}.
In each oscillatory example, this selects $F$, the farther of the two states that cancel the pair.
At \mbox{$\kappa_2/\omega=1.05$} we obtain $S$, the farthest state on the green circle in Fig.~\ref{fig:continuous-preparation}(a).
Since $S$ retains the second mode, we can test whether canceling the first mode alone suffices for the strong effect.
Table~\ref{tab:states} lists the Bloch vectors and leading surviving amplitudes.

The Bloch vector of our reference state $R$ points along $-y$.
At \mbox{$\kappa_2/\omega=1.05$}, $R$ barely excites the slowest mode ($|c_1|=0.00453$).
Although $S$ eliminates the slowest mode, it overtakes $R$ only at $\omega t=345.83$ (Appendix~\ref{sec:prep-checks}).
To show the crossing on the same time scale as in the oscillatory examples, we use $R_x$ along $-x$ in Figs.~\ref{fig:regime-dynamics}(c,d).
This reference excites the slowest mode more strongly ($|c_1|=0.858$).

In Figs.~\ref{fig:regime-dynamics}(a,c,e), the prepared states start farther from stationarity and overtake their references at $\omega t=16.28$, $9.56$, and $9.03$, respectively.
To compare the asymptotic rates, we remove the slowest exponential by multiplying each distance by $e^{\gamma_1 t}$ [Figs.~\ref{fig:regime-dynamics}(b,d,f)].
The rescaled distance approaches a nonzero constant for $R_x$ in the middle row and a periodic function bounded away from zero for $R$ in the outer rows (Appendix~\ref{sec:prep-checks}).

For $F$ and $S$, the rescaled distances tend to zero.
Although $D_S/D_{R_x}$ briefly levels off near $0.97$, $S$ ultimately decays at $\gamma_2$.
For $F$, suppressing the oscillatory pair leaves the third mode with rate $\gamma_3$.
Both rates exceed the corresponding $\gamma_1$, establishing the strong Mpemba effect in all three examples.

\subsection{Relaxation at exceptional points}
\label{sec:jordan}

At either LEP, only one independent eigenoperator survives for the coalesced pair, and the expansion in Eq.~\eqref{eq:modal-expansion} no longer applies.
The slow subspace, however, remains two-dimensional.
An ordinary eigenoperator $R_0^{\rm J}$ and a generalized eigenoperator $R_1^{\rm J}$ form a Jordan chain at the common eigenvalue $\lambda_E$,
\begin{equation}
 (\Lio_+-\lambda_E)R_0^{\rm J}=0,\qquad
 (\Lio_+-\lambda_E)R_1^{\rm J}=R_0^{\rm J} .
 \label{eq:chain}
\end{equation}
Both operators evolve with the same exponential decay rate $\gamma_E=-\lambda_E$, yet the evolution of $R_1^{\rm J}$ also produces a term proportional to $t e^{\lambda_Et}R_0^{\rm J}$.
For initial amplitudes $a$ and $b$ along $R_0^{\rm J}$ and $R_1^{\rm J}$, respectively, the slow part of the deviation is
\begin{equation}
 \delta\rho_s(t)=e^{\lambda_Et}[(a+bt)R_0^{\rm J}+bR_1^{\rm J}].
 \label{eq:jordan-propagator}
\end{equation}

Between the LEPs, setting $c_1=0$ raises the asymptotic decay rate above $\gamma_1$ because $\gamma_2>\gamma_1$.
At an LEP, the contributions from $a$ and $b$ share the same exponential factor $e^{\lambda_E t}$ [Eq.~\eqref{eq:jordan-propagator}].
Setting \mbox{$b=0$} removes the term proportional to $t e^{\lambda_E t}$.
If $a\ne0$, the decay rate remains $\gamma_E$, as in nonreciprocal relaxation at an exceptional point~\cite{Yan2026NonreciprocalQME}.
A higher asymptotic rate therefore requires $a=b=0$.

For the Hermitian chain in Appendix~\ref{sec:sup-jordan}, both amplitudes are real and depend on $\bm r$ as in Eq.~\eqref{eq:real-slow-affine}.
Like $c_1=0$ between the LEPs, $b=0$ at each LEP defines a circle on the Bloch sphere.
Only two points on this circle also satisfy $a=0$.

\begin{figure}[t]
 \centering
 \includegraphics[width=3.38in]{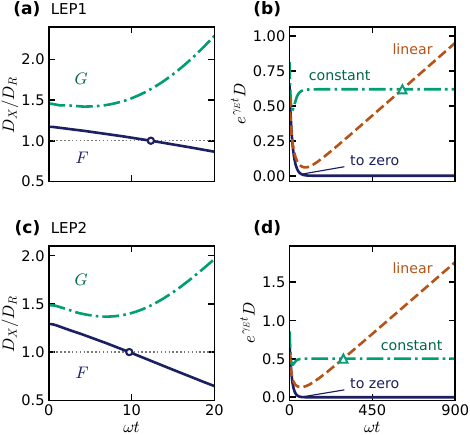}
 \caption{Relaxation at LEP1 (top) and LEP2 (bottom) of Fig.~\ref{fig:full-leps}.
 (a,c) Distance ratios $D_X/D_R$ for $X=F$ (blue solid, $a=b=0$) and $X=G$ (green dash-dotted, $b=0$, $a\ne0$). Circles mark where $F$ overtakes the $-y$ reference $R$.
 (b,d) Distances rescaled by $e^{\gamma_Et}$ for $F$, $G$, and $R$ (orange dashed, $b\ne0$). The rates are $\gamma_E/\omega=0.10079$ at LEP1 and $0.11352$ at LEP2. Triangles mark where $G$ overtakes $R$.}
 \label{fig:jordan-dynamics}
\end{figure}

We compare two ways of preparing the initial state at each LEP.
As before, $F$ is the farther of the two states that eliminate the entire slow contribution (Table~\ref{tab:states}).
We choose $G$ to maximize the initial distance on the $b=0$ circle.
Both start farther from stationarity than the $-y$ reference $R$, which has $b_R\ne0$.

The rescaled distances $e^{\gamma_Et}D_X(t)$ distinguish the three long-time behaviors [Figs.~\ref{fig:jordan-dynamics}(b,d)].
For $F$ the rescaled distance tends to zero because the third mode sets the decay rate.
Its rate $\gamma_3/\omega$ is $0.16203$ at LEP1 and $0.19520$ at LEP2.
This exponential advantage allows $F$ to overtake $R$ at $\omega t=12.32$ and $9.72$, respectively [Figs.~\ref{fig:jordan-dynamics}(a,c)].

For $G$ the rescaled distance approaches a nonzero constant, whereas for $R$ it grows linearly.
The resulting advantage is algebraic, $D_G/D_R\sim |a_G|/(|b_R|t)$.
The leading terms give a crossing time of order $|a_G|/|b_R|$, much longer than $1/\gamma_E$ at both LEPs.
The crossings occur at $\omega t\simeq613$ and $293$ [triangles in Figs.~\ref{fig:jordan-dynamics}(b,d)], at trace distances of about $9\times10^{-28}$ and $2\times10^{-15}$, respectively.
We resolve these crossings by propagating the rescaled deviation in the traceless subspace (Appendix~\ref{sec:prep-checks}).
A state with a smaller nonzero $|a|$ on the $b=0$ circle can overtake $R$ earlier, yet its advantage remains algebraic.

\subsection{Continuous tuning of the initial state}
\label{sec:branches}

Between the LEPs, suppressing the first mode alone can produce the strong Mpemba effect, as it does for $S$.
In the oscillatory regimes and at either LEP, however, exponential acceleration requires eliminating the entire slow contribution.
To use a single preparation rule across both LEPs, we impose the same condition between them.
At $\kappa_2/\omega=1.05$, this condition selects the two intersections in Fig.~\ref{fig:continuous-preparation}(a).

The slow subspace remains two-dimensional even when the eigenoperators coalesce.
Away from an LEP it is spanned by the two slow eigenoperators, and at an LEP by the Jordan chain.
Let $\mathbb P_s$ denote the spectral projector onto this subspace and $\vect{X}$ the vector obtained by stacking the columns of $X$.
To eliminate the entire slow contribution, the initial deviation must satisfy
\begin{equation}
 \mathbb P_s\vect{\rho(\bm r)-\rho_{\rm ss}}=0.
 \label{eq:pair-projector-condition}
\end{equation}
Equation~\eqref{eq:pair-projector-condition} requires \mbox{$c_1=c_2=0$} away from the LEPs and \mbox{$a=b=0$} at either LEP.
Equivalently, the initial deviation has zero overlap with the entire left slow subspace, including the left generalized eigenoperator at an LEP (Appendix~\ref{sec:continuation-proof}).
As long as the slow pair stays isolated from the rest of the spectrum, $\mathbb P_s$ varies smoothly through both coalescences.

Can we satisfy Eq.~\eqref{eq:pair-projector-condition} at each loss by adjusting only the relative weight and phase of $\ket{e,0}$ and $\ket{g,1}$?
For the Bloch vector $\bm r$, Eq.~\eqref{eq:pair-projector-condition} gives real linear constraints.
If they are consistent, we retain the independent equations $\mathsf A\bm r=\bm h$ (Appendix~\ref{sec:sup-sphere}).
At rank two, these equations define two planes that intersect along a line.
Let $\bm r_c$ be the point on the line closest to the origin and $\bm n$ a unit vector along it.
The two pure states at the intersections with the sphere,
\begin{equation}
 \bm r_\pm=\bm r_c\pm\sqrt{1-|\bm r_c|^2}\,\bm n,
 \label{eq:continuous-pair-branches}
\end{equation}
vary smoothly with loss wherever the rank remains two and $|\bm r_c|<1$.

We check 44 losses spanning $0.85\leq\kappa_2/\omega\leq1.30$, including both LEPs.
At each loss, the slow pair is isolated and the unreduced system is consistent with rank two.
The line intersects the sphere at two points, with $|\bm r_c|$ ranging from $0.637$ to $0.807$.
Although the slow eigenvalues coalesce twice [Figs.~\ref{fig:full-leps}(b,c)], the two branches of initial states remain distinct and vary smoothly [Figs.~\ref{fig:continuous-preparation}(b--d)].

At every sampled loss, the states on both branches relax exponentially faster at long times than the same $-y$ reference $R$, which retains a slow contribution.
Only the state $F$ on the branch with $r_z<0$ also starts farther from stationarity than $R$ (Appendix~\ref{sec:continuation-proof}).
Following this branch lets us adjust the relative weight and phase continuously while sustaining the strong Mpemba effect across both LEPs.

\section{Time to reach a prescribed~trace~distance}
\label{sec:dynamics}

\begin{figure}[t]
 \centering
 \includegraphics[width=3.38in]{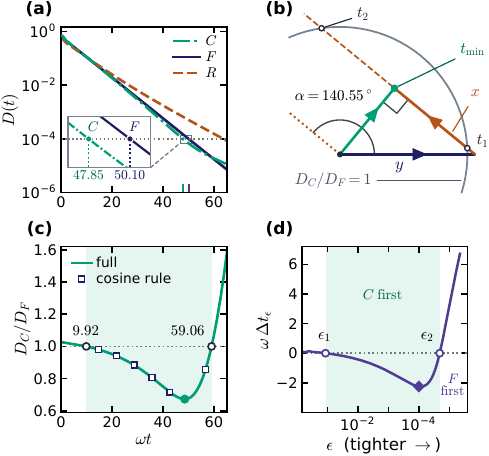}
 \caption{Partial cancellation of two real decay modes at $\kappa_2/\omega=1.05$ with the parameters and cutoff of Fig.~\ref{fig:full-leps}.
 (a) Trace distances for $C$ (green dash-dotted), $F$ (blue solid), and $R$ (orange dashed, $-y$). The inset shows $C$ and $F$ reaching $D=10^{-4}$ (dotted line) at $\omega t=47.85$ and $50.10$, respectively.
 (b) Vector representation of Eq.~\eqref{eq:cosine}, with the third-mode contribution to $F$ setting the unit of length. The arrows show the third-mode (blue) and second-mode (orange) contributions to $C$ and their sum (green) at $t_{\min}$. The gray unit arc marks equal distances in this approximation. Open circles mark the crossings at $t_1$ and $t_2$. The dotted ray gives the second-mode direction. At the minimum, the sum is perpendicular to the path of its tip (dashed line).
 (c) Distance ratio from full propagation (solid) and the cosine rule (squares). Open circles mark the crossings at $t_1$ and $t_2$. Shading marks $D_C<D_F$ and the green dot marks the minimum.
 (d) Arrival-time difference $\Delta t_\epsilon=t_\epsilon^C-t_\epsilon^F$. In the shaded interval $C$ arrives first. Circles mark equal arrival times. At $\epsilon=10^{-4}$ (diamond), $\omega\Delta t_\epsilon=-2.25$.}
 \label{fig:finite-time}
\end{figure}

Between the LEPs, suppressing the slowest mode alone is sufficient to increase the asymptotic rate.
Does eliminating the second mode as well guarantee earlier arrival at a prescribed precision?
For a target trace distance $\epsilon$, we define the arrival time of state $X$ as
\begin{equation}
 t_\epsilon^X=\inf\{t\geq0:D_X(t)\leq\epsilon\}.
 \label{eq:target-time-gain}
\end{equation}
At $\kappa_2/\omega=1.05$, we use the same $-y$ reference $R$ as in the full loss scan.
On the green circle $c_1=0$ in Fig.~\ref{fig:continuous-preparation}(a), we compare $F$ with a nearby state $C$ chosen for early arrival at $\epsilon=10^{-4}$ (Appendix~\ref{sec:prep-checks}).
We keep both states fixed as $\epsilon$ varies.
Their Bloch vectors differ by only $2.9^\circ$, yet $C$ retains a small second-mode amplitude and $F$ eliminates both slow modes.

The initial distances are $0.710$ for $C$, $0.692$ for $F$, and $0.566$ for $R$ (Table~\ref{tab:finite-target-states}).
Both $C$ and $F$ exhibit the strong effect relative to $R$, with asymptotic rates $\gamma_2=0.11441\omega$ and $\gamma_3=0.17558\omega$, respectively, compared with $\gamma_1=0.09744\omega$ for $R$.
Yet the inset of Fig.~\ref{fig:finite-time}(a) shows $C$ reaching $10^{-4}$ before $F$, despite starting farther away and decaying more slowly at long times.
State $C$ overtakes $F$ and later falls behind again [shaded region in Fig.~\ref{fig:finite-time}(c)].

The third mode alone would favor $F$.
At $\omega t=40$, half the trace norm of this contribution is larger for $C$ than for $F$ ($6.24$ versus $5.89$ in units of $10^{-4}$).
For $C$, the second mode partially cancels the third in $\delta\rho_C(t)$ before we take the norm, reducing the distance to $4.42\times10^{-4}$.
At this loss, both $\lambda_2$ and $\lambda_3$ are real (Appendix~\ref{sec:prep-checks}).
We can therefore choose Hermitian $R_2$ and $R_3$ with real amplitudes.
To follow this cancellation in time, we neglect modes faster than the third and divide out the common factor $e^{-\gamma_3 t}$,
\begin{equation}
 \frac{D_C(t)}{D_F(t)}\simeq
 \frac{\norm{c_3^C R_3+e^{(\gamma_3-\gamma_2)t}c_2^C R_2}_1}
      {\norm{c_3^F R_3}_1}.
 \label{eq:trace-ratio}
\end{equation}
Equation~\eqref{eq:trace-ratio} retains the full trace norm of the surviving contributions.

To see when the ratio falls below unity, we add the two contributions as vectors in the plane spanned by $R_2$ and $R_3$.
On a two-dimensional Hilbert space, a traceless Hermitian operator $A$ has eigenvalues $\pm s$, giving $\norm{A}_1/2=\norm{A}_F/\sqrt{2}$ in terms of the Frobenius norm $\norm{A}_F$.
Here $R_2$ and $R_3$ have almost all their weight in the same two-dimensional Hilbert subspace.
This subspace is spanned by the two leading eigenvectors of $R_2^2+R_3^2$ for Hermitian modes of unit Frobenius norm.
It need not coincide with the span of the two bare preparation states.
The norm relation holds to high accuracy for real linear combinations of $R_2$ and $R_3$ (Appendix~\ref{sec:plane}).

At each time we take the Frobenius norm of the third-mode contribution to $F$ as the unit of length.
For $C$, the second and third contributions then have lengths $x(t)=0.04202\,e^{(\gamma_3-\gamma_2)t}$ and $y=1.05831$, respectively.
The signed contributions $c_2^C R_2$ and $c_3^C R_3$ form a Hilbert--Schmidt angle $\alpha\simeq140.55^\circ$.
With the norm relation above, the cosine rule gives
\begin{equation}
 \frac{D_C(t)}{D_F(t)}
 \simeq\sqrt{x(t)^2+y^2+2x(t)y\cos\alpha}.
 \label{eq:cosine}
\end{equation}

In the cosine approximation, the gray unit arc in Fig.~\ref{fig:finite-time}(b) marks equal distances for $C$ and $F$.
Both contributions to $C$ decay, yet the relative length $x(t)$ grows because $\gamma_2<\gamma_3$.
At $t=0$ the vector sum in Eq.~\eqref{eq:cosine} has length greater than unity because $y-x(0)>1$.
Since $\alpha$ is obtuse and $x(0)<-y\cos\alpha$, the tip initially moves toward the origin along the dashed line.
At $\omega t_{\min}\simeq48.52$ the sum is perpendicular to that line and has its minimum length $y\sin\alpha\simeq0.6725$.
The tip therefore crosses the arc twice, at $\omega t_1=9.92$ on the way in and $\omega t_2=59.06$ on the way out.
Full propagation and the two-mode trace norm reproduce both crossing times, the time of the minimum, and the minimum ratio to the precision shown [Fig.~\ref{fig:finite-time}(c) and Appendix~\ref{sec:plane}].

We now compare the arrival times using $\Delta t_\epsilon=t_\epsilon^C-t_\epsilon^F$ [Fig.~\ref{fig:finite-time}(d)].
Both distances decrease monotonically because the evolution contracts trace distance to the common stationary state.
Because $D_C(t)<D_F(t)$ between $t_1$ and $t_2$ [Fig.~\ref{fig:finite-time}(c)], we obtain $\Delta t_\epsilon<0$ for targets between the corresponding crossing distances $\epsilon_1\simeq0.116$ and $\epsilon_2\simeq2.07\times10^{-5}$.
At either endpoint the arrival times coincide.
For tighter targets $F$ arrives first.
For looser targets $F$ also arrives first unless $\epsilon\geq D_C(0)$, in which case both states meet the target at $t=0$.

At $\epsilon=10^{-4}$, $\omega t_\epsilon$ is $47.85$ for $C$, $50.10$ for $F$, and $63.73$ for $R$.
This gives $\omega\Delta t_\epsilon=-2.25$ [diamond in Fig.~\ref{fig:finite-time}(d)].
Thus $C$ saves $4.5\%$ in arrival time relative to $F$, whereas its largest trace-distance reduction at equal times is $32.8\%$ (at $t_{\min}$).

Earlier arrival is also possible at an LEP without eliminating the entire Jordan block.
At LEP1 we compare $F$ from Fig.~\ref{fig:jordan-dynamics}(a) with another state $G'$ on the $b=0$ circle.
Choosing $G'$ for early arrival at $\epsilon=10^{-4}$ instead of maximizing the initial distance reduces the surviving slow amplitude from $|a_G|=0.877$ to $|a_{G'}|=0.0229$.
Initially farther from stationarity than $F$ and $R$, $G'$ overtakes $R$ much earlier than $G$, at $D=0.087$ (Appendix~\ref{sec:prep-checks}).
It reaches $10^{-4}$ at $\omega t=52.33$, ahead of $F$ ($53.87$) and $R$ ($64.74$).
When $G'$ reaches the target, half the trace norm of its third-mode contribution is $1.322\times10^{-4}$, larger than $D_F=1.282\times10^{-4}$ at that instant.
The surviving slow exponential partially cancels the third mode in $\delta\rho_{G'}(t)$, reducing $D_{G'}$ to $10^{-4}$.
At long times, however, the advantage of $G'$ over $R$ is only algebraic.
By eliminating the full Jordan contribution, $F$ relaxes exponentially faster than both.

\section{Conclusion}
\label{sec:conclusion}

In the anisotropic Rabi model with two-photon loss, increasing dissipation drives the two slowest positive-parity modes through two second-order LEPs.
The effective two-level model explains why.
As the coupled two-photon state broadens, the dispersive shift it induces weakens and the lowest dark doublet passes through resonance.
The slow modes stop oscillating before resonance and resume oscillating beyond it, even as the effective damping increases.

Tracking the full two-dimensional slow subspace allows us to sustain the quantum strong Mpemba effect across both LEPs.
At each LEP, only one independent eigenoperator survives, yet removing only the time-weighted term leaves the asymptotic rate unchanged.
The slow subspace remains isolated and varies smoothly with loss.
We tune the relative weight and phase of $\ket{e,0}$ and $\ket{g,1}$ until the initial deviation from stationarity has zero spectral projection onto the slow subspace.
This condition yields two continuous branches over the sampled loss range.
Along one branch, the prepared state starts farther from stationarity than a fixed reference and relaxes exponentially faster.

A higher asymptotic decay rate, however, does not guarantee earlier arrival at a prescribed trace distance.
Between the LEPs, a weak second mode can partially cancel the third before dominating at long times.
A state suppressing only the slowest mode can then reach intermediate targets ahead of one that suppresses both slow modes.
At the first LEP, the slow exponential that survives removal of the time-weighted term can play the same role.

Tracking the slow subspace tells us how to vary the initial state with loss to maintain exponential acceleration across both LEPs.
At fixed loss, changing only the target trace distance can reverse the order in which two states reach it.
For rapid relaxation to a prescribed precision, it can therefore be advantageous to retain a slow mode that partially cancels a faster one.

\begin{acknowledgments}
This work was supported by the National Natural Science Foundation of China
(Grant No.~12205383) and the Hunan Provincial Natural Science
Foundation (Grant No.~2024JJ6483).
\end{acknowledgments}

\appendix

\section{Reduced models and conventions}
\label{sec:reduced-methods}

\subsection{Parity reduction and vectorization}
\label{sec:sup-conventions}

We set $\omega=1$ in the calculations and restore units where indicated.
The spin basis is ordered as $(\ket{e},\ket{g})$, with $\sigma_z\ket{e}=\ket{e}$ and $\sigma_z\ket{g}=-\ket{g}$.
We group the basis states by spin before truncating the photon number at $N_{\rm cut}-1$,
\begin{equation}
 \{\ket{e,0},\ldots,\ket{e,N_{\rm cut}-1},
   \ket{g,0},\ldots,\ket{g,N_{\rm cut}-1}\}.
 \label{eq:sup-full-basis}
\end{equation}

For the positive-parity calculations, we keep only states with $P=+1$, namely $\ket{e,n}$ for even $n$ and $\ket{g,n}$ for odd $n$.
We retain their order in Eq.~\eqref{eq:sup-full-basis} for the full calculation and order the three states in Eq.~\eqref{eq:three-state-model} by increasing bare energy.
For the even cutoffs used here, the positive-parity Hilbert space has dimension $N_{\rm cut}$ and the corresponding Liouville space has dimension $N_{\rm cut}^2$.

We use $\operatorname{vec}_F$ for column-major vectorization, stacking the columns of $\rho$ to form $\vect{\rho}=\operatorname{vec}_F(\rho)$.
In this convention,
\begin{equation}
 \operatorname{vec}_{F}(A\rho B)
 =(B^T\otimes A)\operatorname{vec}_{F}(\rho).
 \label{eq:sup-vectorization}
\end{equation}
Restricting both $H$ and $J=a^2$ to a fixed parity sector gives the following matrix for the generator in Eq.~\eqref{eq:master-equation},
\begin{equation}
 \begin{aligned}
 \mathbb L={}&-i(I\otimes H-H^T\otimes I)+\kappa_2 J^*\otimes J\\
 &-\frac{\kappa_2}{2}\bigl[I\otimes J^\dagger J+(J^\dagger J)^T\otimes I\bigr].
 \end{aligned}
 \label{eq:sup-liouvillian-matrix}
\end{equation}

At the five representative losses we check Eq.~\eqref{eq:sup-liouvillian-matrix} by applying both forms of the generator to every matrix unit in each parity sector.
We write $\mathbb L_+$ for the matrix of $\Lio_+$ in the positive sector.
To check the uniqueness of $\rho_{\rm ss}$, we compute the singular values of $\mathbb L_+/\omega$ at the 44 losses in Appendix~\ref{sec:continuation-proof}.
At cutoffs 10 and 12, only one singular value falls below $10^{-9}$ and the next exceeds $0.04$.
All nonstationary eigenvalues have negative real parts.
Solving the stationary equation with unit trace gives a Hermitian $\rho_{\rm ss}$ with residual $\norm{\mathbb L_+\vect{\rho_{\rm ss}}}_2/\omega<10^{-14}$ and smallest eigenvalue above $-10^{-12}$.

In the convention of Li \textit{et al.}~\cite{Li2024ARM2ph}, the coefficient of $a^2\rho a^{\dagger 2}$ is $2\kappa_{\rm Li}$.
Thus their rate and ours are related by $\kappa_2=2\kappa_{\rm Li}$.
We use the Rabi parity convention $P=\sigma_z(-1)^{a^\dagger a}$ of Ref.~\cite{Li2026LevelStatistics}, whereas Ref.~\cite{Li2024ARM2ph} uses $-P$.
The sector containing $\ket{e,0}$ thus has negative parity there and positive parity here.

\subsection{Three-state projection}
\label{sec:sup-three-state}

To measure how much of a slow right eigenoperator $X$ lies in the three-state subspace, let $\Pi_3$ project onto
\begin{equation}
 \mathcal H_3=\operatorname{span}\{\ket{e,0},\ket{g,1},\ket{e,2}\}.
 \label{eq:sup-three-space}
\end{equation}
The fraction of the squared Frobenius norm retained by the projection is
\begin{equation}
 W_3(X)=\frac{\|\Pi_3 X\Pi_3\|_F^2}{\|X\|_F^2}.
 \label{eq:three-state-support}
\end{equation}
Figure~\ref{fig:full-leps}(e) shows the weight outside this subspace, scaled as $10^5(1-W_3)$.
Inside this subspace $a\sigma_+\ket{g,1}=\ket{e,0}$, $a^\dagger\sigma_+\ket{g,1}=\sqrt2\ket{e,2}$, and $a^2\ket{e,2}=\sqrt2\ket{e,0}$.
Together with the bare energies, these matrix elements yield $H_3$ and $J_3$ in Eq.~\eqref{eq:three-state-model}, which give the $9\times9$ generator when substituted into Eq.~\eqref{eq:sup-liouvillian-matrix}.

\subsection{Bright-state elimination and mode coalescence}
\label{sec:sup-elimination}

Eliminating $\ket B$ requires both its linewidth during conditional evolution without a jump and the return of population to $\ket0$ when a jump occurs.
This distinction between conditional and full Lindblad dynamics also arises in incoherently pumped Rabi systems~\cite{Zhou2026OpenBatteries}.
Writing $E_B$ and $E_1$ for the bare energies of $\ket B$ and $\ket1$, we obtain the detuning and the bright-state resolvent
\begin{equation}
 \Delta_+=E_B-E_1=\omega+\Omega,
 \qquad
 G_B=\frac{\ket B\bra B}{\Delta_+-i\kappa_2}.
 \label{eq:sup-bright-resolvent}
\end{equation}
The imaginary term in the denominator comes from the physical jump $\sqrt{\kappa_2}J_3$, which contributes $-i(\kappa_2/2)J_3^\dagger J_3=-i\kappa_2\ket{B}\bra{B}$ to the no-jump Hamiltonian.
With $V_+=\sqrt{2}g_c\ket{B}\bra{1}$, the effective operator formalism~\cite{Reiter2012EffectiveOperators} gives the leading effective jump, up to an overall phase,
\begin{equation}
 J_{\rm eff}=\sqrt{\kappa_2}J_3G_BV_+
 =\frac{2\sqrt{\kappa_2}g_c}{\Delta_+-i\kappa_2}
   \ket 0\bra 1.
 \label{eq:sup-effective-jump}
\end{equation}
This jump already includes $\sqrt{\kappa_2}$.
The squared magnitude of its matrix element and the real part of Eq.~\eqref{eq:response} give
\begin{equation}
 \Gamma_+=\frac{4\kappa_2g_c^2}{\Delta_+^2+\kappa_2^2},
 \quad
 \chi_+=-\frac{2g_c^2\Delta_+}{\Delta_+^2+\kappa_2^2}.
 \label{eq:sup-gamma}
\end{equation}

To identify the coalescing modes, we write the dynamics of the effective doublet in Bloch coordinates.
We use Pauli matrices $\tau_j$ in the order $(\ket{1},\ket{0})$, with $\tau_z=\ket{1}\bra{1}-\ket{0}\bra{0}$ and $\tau_-=\ket{0}\bra{1}$.
We define the Bloch components by $u_j=\Tr(\rho\tau_j)$.
For the initial state in Eq.~\eqref{eq:preparation-bloch}, reversing the basis order gives $\bm u(0)=(r_x,-r_y,-r_z)$.
The effective generator is
\begin{equation}
 \Lio_{\rm eff}\rho=-i\left[\frac{\delta_+}{2}\tau_z+g_r\tau_x,\rho\right]
 +\Gamma_+\Diss[\tau_-]\rho.
 \label{eq:sup-effective-master}
\end{equation}
This generator yields $\dot{\bm u}=M\bm u+(0,0,-\Gamma_+)^T$, where the homogeneous matrix is
\begin{equation}
 M=
 \begin{pmatrix}
  -\Gamma_+/2&-\delta_+&0\\
  \delta_+&-\Gamma_+/2&-2g_r\\
  0&2g_r&-\Gamma_+
 \end{pmatrix}.
 \label{eq:sup-bloch-matrix}
\end{equation}
The affine term shifts the stationary point without changing the relaxation eigenvalues.
The characteristic equation of $M$ is
\begin{equation}
 \begin{aligned}
 0={}&4\lambda^3+8\Gamma_+\lambda^2\\
 &+(5\Gamma_+^2+4\delta_+^2+16g_r^2)\lambda\\
 &+\Gamma_+^3+4\Gamma_+\delta_+^2+8g_r^2\Gamma_+.
 \end{aligned}
 \label{eq:sup-bloch-characteristic}
\end{equation}
At least two roots coincide if and only if the cubic discriminant vanishes.
In terms of $d=\delta_+/(2g_r)$ and $\eta=\Gamma_+/(8g_r)$ this condition reads
\begin{equation}
 \begin{aligned}
 0={}&1-\eta^2+d^2(16\eta^4-20\eta^2+3)\\
     &+d^4(8\eta^2+3)+d^6 .
 \end{aligned}
 \label{eq:sup-effective-boundary}
\end{equation}
At resonance ($d=0$), critical damping occurs at $\eta=1$.
There the two faster modes coalesce at $-6g_r$, whereas the decoupled $u_x$ mode remains at $-4g_r$.
For \mbox{$0<|d|\le 1/(2\sqrt{2})$}, the two branches of Eq.~\eqref{eq:sup-effective-boundary} can equivalently be written as
\begin{equation}
 \eta^2=\frac{1+20d^2-8d^4\pm(1-8d^2)^{3/2}}{32d^2}.
 \label{eq:sup-effective-branches}
\end{equation}
On the lower branch (minus sign), the two faster modes coalesce, whereas on the upper branch (plus sign), the two slower modes coalesce.
The branches meet at \mbox{$|d|=1/(2\sqrt{2})$}, where all three eigenvalues coincide.
The loss sweep in Fig.~\ref{fig:mechanism}(d) crosses the upper branch twice, giving the two values for the effective doublet in Table~\ref{tab:sup-reduced-leps}.

The expansion parameters for the elimination are $\sqrt{2}g_c/|\Delta_+-i\kappa_2|$ and $g_r/|\Delta_+-i\kappa_2|$.
Across the sampled interval $0.85\leq\kappa_2/\omega\leq1.30$, the first ratio ranges from $0.32$ to $0.36$.
The size of this ratio limits the accuracy of the second-order LEP locations in Table~\ref{tab:sup-reduced-leps}.
We therefore use the full positive-parity block to locate the LEPs for state preparation.

\section{Spectral projection and state preparation}
\label{sec:preparation-methods}

\subsection{Affine constraints on the Bloch sphere}
\label{sec:sup-sphere}

In the positive sector the operators of Eq.~\eqref{eq:preparation-bloch} have support only on $\ket{0}=\ket{e,0}$ and $\ket{1}=\ket{g,1}$,
\begin{equation}
 \begin{aligned}
 2B_0&=\ket0\bra0+\ket1\bra1,\\
 2B_x&=\ket0\bra1+\ket1\bra0,\\
 2B_y&=-i\ket0\bra1+i\ket1\bra0,\\
 2B_z&=\ket0\bra0-\ket1\bra1.
 \end{aligned}
 \label{eq:sup-bloch-basis}
\end{equation}
The inner product $\hs{L}{X}=\Tr(L^\dagger X)$ gives the offset and slopes in Eq.~\eqref{eq:real-slow-affine} for each left operator $L_j$,
\begin{equation}
 q_{j0}=\hs{L_j}{B_0-\rho_{\rm ss}},
 \quad q_{j\mu}=\hs{L_j}{B_\mu}.
 \label{eq:sup-q-definition}
\end{equation}
To extract the independent real constraints, we stack the real and imaginary parts of the rows $\bm q_j^T$ and offsets $-q_{j0}$ into $\mathsf A_{\rm raw}\bm r=\bm h_{\rm raw}$.
In the singular value decomposition $\mathsf A_{\rm raw}=U\Sigma V^T$, we retain the singular values $s_j>10^{-9}s_1$, where $s_1$ is the largest.
Writing $U_r$, $\Sigma_r$, and $V_r$ for the factors corresponding to the $r$ retained singular values gives the reduced system
\begin{equation}
 \mathsf A\bm r=\bm h,\quad
 \mathsf A=V_r^T,\quad \bm h=\Sigma_r^{-1}U_r^T\bm h_{\rm raw}.
 \label{eq:sup-svd-compression}
\end{equation}
The reduced system has full row rank.
To check consistency of the raw real system, we verify that the component of $\bm h_{\rm raw}$ orthogonal to the columns of $U_r$ vanishes within numerical tolerance.
We also substitute the resulting initial states into the original complex conditions.

Since the rows of $\mathsf A$ are orthonormal, the solution closest to the origin is $\bm r_c=\mathsf A^T\bm h$.
The remaining right singular vectors span the null space of $\mathsf A$.
For $|\bm r_c|<1$, the pure-state solutions lie at distance $R_S=\sqrt{1-|\bm r_c|^2}$ from $\bm r_c$.
At rank one, two orthonormal null vectors $\bm n_1,\bm n_2$ give the circle
\begin{equation}
 \bm r(\varphi)=\bm r_c+R_S
 (\bm n_1\cos\varphi+\bm n_2\sin\varphi).
 \label{eq:sup-circle}
\end{equation}
At rank two, a unit null vector $\bm n$ gives the two pure states in Eq.~\eqref{eq:continuous-pair-branches}.
For either rank, tangency at $|\bm r_c|=1$ gives only $\bm r_c$, and $|\bm r_c|>1$ gives no pure state.

\subsection{Jordan chains at coalescence}
\label{sec:sup-jordan}

For $A_E=\mathbb L_+-\lambda_E I$, Eq.~\eqref{eq:chain} and its dual read
\begin{alignat}{2}
 A_E\vect{R_0^{\rm J}}&=0, &\qquad A_E\vect{R_1^{\rm J}}&=\vect{R_0^{\rm J}},
 \label{eq:sup-right-chain}\\
 A_E^\dagger\vect{L_0^{\rm J}}&=\vect{L_1^{\rm J}}, &\qquad A_E^\dagger\vect{L_1^{\rm J}}&=0 .
 \label{eq:sup-left-chain}
\end{alignat}
Here $L_1^{\rm J}$ is the ordinary left eigenoperator and $L_0^{\rm J}$ is the generalized left eigenoperator.
Since $\lambda_E$ is real and $\Lio_+$ preserves Hermiticity, we can choose all four operators to be Hermitian.
Up to an overall sign, we fix the freedom in the right chain by $\norm{R_0^{\rm J}}_F=1$ and $\hs{R_0^{\rm J}}{R_1^{\rm J}}=0$, and we normalize the left chain by $\hs{L_i^{\rm J}}{R_j^{\rm J}}=\delta_{ij}$ for $i,j=0,1$.
The right and left singular vectors of $A_E$ corresponding to its smallest singular value determine $R_0^{\rm J}$ and $L_1^{\rm J}$, respectively.
We solve $A_E\vect{R_1^{\rm J}}=\vect{R_0^{\rm J}}$ by least squares with $\hs{R_0^{\rm J}}{R_1^{\rm J}}=0$ and rescale $L_1^{\rm J}$ to give $\hs{L_1^{\rm J}}{R_1^{\rm J}}=1$.
We then solve $A_E^\dagger\vect{L_0^{\rm J}}=\vect{L_1^{\rm J}}$ together with $\hs{L_0^{\rm J}}{R_1^{\rm J}}=0$ by least squares.
In exact arithmetic the chain equations give $\hs{L_0^{\rm J}}{R_0^{\rm J}}=\hs{L_1^{\rm J}}{R_1^{\rm J}}=1$.
To correct for roundoff, we rescale both left operators by the same factor.
The amplitudes in Eq.~\eqref{eq:jordan-propagator} are
\begin{equation}
 a=\hs{L_0^{\rm J}}{\delta\rho(0)},\quad
 b=\hs{L_1^{\rm J}}{\delta\rho(0)}.
 \label{eq:sup-jordan-coefficients}
\end{equation}
With $R_0^{\rm J}$ dimensionless, $R_1^{\rm J}$ has units of time.
The dual normalization makes $L_0^{\rm J}$ and $a$ dimensionless, whereas $L_1^{\rm J}$ and $b$ have units of frequency.
For a real parameter $\xi$ with units of time, the shift $R_1^{\rm J}\mapsto R_1^{\rm J}+\xi R_0^{\rm J}$ requires $L_0^{\rm J}\mapsto L_0^{\rm J}-\xi L_1^{\rm J}$ to preserve duality.
This leaves $b$ fixed and sends $a$ to $a-\xi b$.
Both $b=0$ and $a=b=0$ are gauge independent. When $b=0$, the shift also leaves $|a|$ unchanged.

\subsection{The left slow subspace}
\label{sec:continuation-proof}

To follow the slow pair through coalescence, we choose a contour $\mathcal{C}$ enclosing its two eigenvalues and no others.
The corresponding spectral projector is
\begin{equation}
 \mathbb P_s=\frac{1}{2\pi i}\oint_{\mathcal C}(zI-\mathbb L_+)^{-1}\,dz.
\end{equation}
The resolvent on $\mathcal C$ remains finite even when the two enclosed eigenvalues coalesce.
Because $\mathbb L_+$ depends smoothly on $\kappa_2$, the projector $\mathbb P_s$ varies smoothly with loss as long as the enclosed pair stays isolated from the rest of the spectrum.
The range of $\mathbb P_s^\dagger$ is the left generalized slow subspace.
If the columns of $U_s$ form an orthonormal basis of this subspace, then $\ker\mathbb P_s=(\operatorname{Ran}U_s)^\perp$.
Thus Eq.~\eqref{eq:pair-projector-condition} is equivalent to
\begin{equation}
 U_s^\dagger\vect{\rho(\bm r)-\rho_{\rm ss}}=0 .
 \label{eq:left-pair}
\end{equation}
Orthogonality to the right slow subspace would generally give a different condition.

We obtain $U_s$ from the first two columns of an ordered complex Schur basis of $\mathbb L_+^\dagger$.
We group the conjugates of the two leading nonstationary eigenvalues together.
Around each conjugate we use a selection radius of $0.4$ times the minimum separation of the pair from the remaining spectrum.
This selects exactly two eigenvalues, counting multiplicity, even at an LEP.
Taking real and imaginary parts of Eq.~\eqref{eq:left-pair} gives the four rows of the raw real system $\mathsf A_{\rm raw}\bm r=\bm h_{\rm raw}$ in Appendix~\ref{sec:sup-sphere}.

We sample 41 equally spaced losses from $0.85\omega$ to $1.30\omega$ and add both LEPs and $1.05\omega$.
Across these 44 losses, the minimum separation of the slow pair from the remaining spectrum is $0.05144\omega$ at both $N_{\rm cut}=10$ and $12$.
At every sampled loss the raw real system has rank two.
For both solutions $\bm r_\pm$ the residual norm in Eq.~\eqref{eq:left-pair} stays below $4\times10^{-13}$, confirming consistency.
Together with $|\bm r_c|\leq0.807<1$ (Sec.~\ref{sec:branches}), these checks support two smooth branches over the sampled loss range.
Matching the two branches by the sign of $r_z$ gives a maximum component change below $5\times10^{-12}$ between cutoffs.

To determine which branch exhibits the strong effect, we compare both with the same $-y$ reference.
At both cutoffs and all 44 losses, the norm of the left-hand side of Eq.~\eqref{eq:left-pair} exceeds $0.016$ for this reference, and $\gamma_3-\gamma_2>0.049\omega$ (with $\gamma_2=\gamma_E$ at the LEPs).
Both prepared states therefore relax exponentially faster than the reference.
Relative to the reference, the initial trace distance is larger by more than $0.052$ on the branch with $r_z<0$ and smaller by more than $0.478$ on the branch with $r_z>0$.

\section{Numerical checks and representative preparations}
\label{sec:checked-dynamics}

\subsection{Exceptional-point and parity checks}
\label{sec:sup-lep}

The squared splitting $(\lambda_+-\lambda_-)^2$ is negative for a complex conjugate pair and positive for two distinct real eigenvalues.
We bracket sign changes of its real part and refine each root by Brent's method with absolute tolerance $10^{-14}\omega$ and relative tolerance $10^{-14}$.
At each unrounded root we use a numerical eigensolver that returns both left and right eigenvectors.
We take $\lambda_E$ to be the real part of the mean of the two slow eigenvalues from this calculation.
We construct the Jordan chains starting from the singular vectors of $A_E$ as described in Appendix~\ref{sec:sup-jordan}.
Across even cutoffs 6 through 12, each root shifts by less than $3.3\times 10^{-9}\omega$.
Across cutoffs 8, 10, 12, and 16, each root location agrees within approximately $2\times 10^{-12}\omega$.
At the two loss values used for Fig.~\ref{fig:jordan-dynamics}, $|(\lambda_+-\lambda_-)^2|$ at $N_{\rm cut}=10$ is below $4\times 10^{-15}\omega^2$.

To check that each root corresponds to a single Jordan chain of length two, we compute the nullities of $A_E/\omega$ and $(A_E/\omega)^2$.
With an absolute singular-value threshold of $10^{-9}$, we obtain one and two, respectively.
At both LEPs for each cutoff $N_{\rm cut}=6,8,10,12,16$, the singular values counted as zero are below $5\times10^{-12}$, whereas the next exceeds $2\times10^{-3}$.
In this calculation the chain and duality residuals at cutoffs 10 and 12 are below $5\times10^{-12}$ in units with $\omega=1$.

We also test the square-root splitting in Fig.~\ref{fig:full-leps}(d).
On~each side $s$ of LEP $\ell$, we fit
\begin{equation}
 |\lambda_+-\lambda_-|=A_{\ell s}|\kappa_2-\kappa_{E\ell}|^{\beta_{\ell s}}.
 \label{eq:puiseux-splitting}
\end{equation}
We use unweighted least squares in log-log coordinates with 36 logarithmically spaced offsets $10^{-7}\leq {|\kappa_2-\kappa_{E\ell}|/\omega}\leq10^{-2.3}$ per side.
At $N_{\rm cut}=10$ the exponents below and above LEP1 are $0.500490$ and $0.499504$, respectively.
At LEP2 they are $0.499482$ and $0.500511$.
Their mean $\bar\beta=0.499997$ and standard deviation $0.000504$ are consistent with square-root splitting.
Because individual eigenvalues are sensitive to roundoff near coalescence, the stability of the roots and nullities above provides an independent check.

The parity comparison uses 41 equally spaced losses between $0.85\omega$ and $1.30\omega$ at cutoffs 10 and 12, with additional cutoff checks at the five representative losses.
At $\kappa_2/\omega=1.05$, the negative-sector slow pair is $\lambda_\pm/\omega=-0.0006690\pm 2.05914i$.
Its frequency closely matches the splitting $\sqrt{(\omega+\Omega)^2+4g_c^2}=2.05913\omega$ of the two jump-dark states at $g_r=0$.
Across these sampled losses, $-\operatorname{Re}\lambda_\pm/\omega<7.77\times10^{-4}$ and $|\operatorname{Im}\lambda_\pm|/\omega\ge 2.05913$.
At the five representative losses, the three slowest nonstationary eigenvalues in the negative sector change by less than $1.1\times 10^{-13}\omega$ between cutoffs 12 and 16.
The leading pair thus remains oscillatory at all sampled losses.

\begin{table}[tbp]\small
\setlength{\abovecaptionskip}{3pt}
\caption{Bloch vectors of $F$ and $S$ in Fig.~\ref{fig:regime-dynamics} and $F$ in Fig.~\ref{fig:jordan-dynamics}, together with the magnitude of their leading surviving amplitude ($N_{\rm cut}=10$).
For $S$ at $\kappa_2/\omega=1.05$ the amplitude is $|c_2|$. In the other four rows $F$ eliminates the entire slow contribution, leaving $|c_3|$.}
\label{tab:states}
\begin{ruledtabular}
\setlength{\tabcolsep}{3pt}
\begin{tabular}{cD{.}{.}{6}*{3}{D{.}{.}{4}}D{.}{.}{3}}
State & \multicolumn{1}{c}{$\kappa_2/\omega$} & \multicolumn{1}{c}{$r_x$} & \multicolumn{1}{c}{$r_y$} & \multicolumn{1}{c}{$r_z$} & \multicolumn{1}{c}{$|c_j|$}\\
\hline
$F$ & 0.85 & -0.0254 & -0.9916 & -0.1272 & 0.791\\
$F$ & 0.962748 & 0.0099 & -0.9708 & -0.2397 & 0.873\\
$S$ & 1.05 & 0.2887 & 0.3168 & -0.9035 & 1.546\\
$F$ & 1.194110 & 0.0589 & -0.8989 & -0.4342 & 1.027\\
$F$ & 1.30 & 0.0747 & -0.8617 & -0.5019 & 1.085\\
\end{tabular}
\end{ruledtabular}
\vspace{3pt}
\end{table}

\subsection{Preparations and trace-distance checks}\label{sec:prep-checks}

All dynamical comparisons use the full positive-parity generator.
Table~\ref{tab:states} gives the Bloch vectors for Figs.~\ref{fig:regime-dynamics} and \ref{fig:jordan-dynamics} in the convention of Eq.~\eqref{eq:preparation-bloch}.
State $F$ is the farther of the two solutions that eliminate the entire slow contribution.
State $S$ is chosen on the $c_1=0$ circle at $\kappa_2/\omega=1.05$ to maximize the initial distance.
The reference is $R_x$ with Bloch vector $(-1,0,0)$ for $S$ and $R$ with $(0,-1,0)$ for all other rows.
We report the computed Bloch coordinates to four decimal places.
For the dynamics, mode amplitudes, and residuals, we use the unrounded solutions of the affine constraints.
To report amplitudes, we normalize each ordinary right eigenoperator to unit Frobenius norm and its left partner by $\Tr(L_j^\dagger R_j)=1$.

\begin{table}[tbp]\small
\setlength{\abovecaptionskip}{3pt}
\caption{Bloch vector, initial trace distance, and magnitude $|c_j|$ of the leading surviving amplitude for Fig.~\ref{fig:finite-time} at $\kappa_2/\omega=1.05$ ($N_{\rm cut}=10$).
Here $j=2,3,1$ for $C,F,R$, respectively.}
\label{tab:finite-target-states}
\begin{ruledtabular}
\setlength{\tabcolsep}{2pt}
\begin{tabular}{c*{3}{D{.}{.}{4}}D{.}{.}{3}D{.}{.}{5}}
State & \multicolumn{1}{c}{$r_x$} & \multicolumn{1}{c}{$r_y$} & \multicolumn{1}{c}{$r_z$} & \multicolumn{1}{c}{$D(0)$} & \multicolumn{1}{c}{$|c_j|$}\\
\hline
$C$ & 0.0384 & -0.9291 & -0.3678 & 0.710 & 0.0393\\
$F$ & 0.0313 & -0.9466 & -0.3208 & 0.692 & 0.935\\
$R$ & 0 & -1 & 0 & 0.566 & 0.00453\\
\end{tabular}
\end{ruledtabular}
\vspace{3pt}
\end{table}

At each LEP, we choose $G$ on the $b=0$ circle to maximize the initial distance.
For both $G$ and $S$, we evaluate the initial distance at 256 equally spaced angles on the constraint circle and locally refine the angle around the largest sampled value by a bounded scalar search.
The Bloch vectors of $G$ are $(0.7377,-0.4172,-0.5308)$ at LEP1 and $(-0.5995,-0.4190,-0.6819)$ at LEP2.
In the dual-chain normalization of Appendix~\ref{sec:sup-jordan}, $|b_G|/\omega<10^{-12}$, whereas $|a_G|=0.877$ and $0.713$.
For the same reference state $R$, $|b_R|/\omega=0.00165$ at LEP1 and $0.00296$ at LEP2.
Equating the leading terms of the rescaled distances gives the estimate $|a_G|/|b_R|$ for the crossing time.
The unrounded amplitudes give $533/\omega$ and $241/\omega$.
These estimates neglect the time-independent terms $a_R R_0^{\rm J}+b_R R_1^{\rm J}$ in the rescaled Jordan contribution of $R$ and therefore give only the scale of the crossing times.

To resolve crossings at very small distances, we propagate $e^{\gamma t}\delta\rho$ directly with $\Lio_++\gamma I$ in an orthonormal basis of traceless operators.
This excludes the stationary direction before exponentiation.
We use $\gamma=\gamma_1$ in Fig.~\ref{fig:regime-dynamics} and $\gamma=\gamma_E$ in Fig.~\ref{fig:jordan-dynamics}.
At $\kappa_2/\omega=1.05$, $S$ overtakes $R$ at $\omega t=345.83$ and $D\simeq7.16\times10^{-18}$ for $N_{\rm cut}=10$ and 12.
At the LEPs we also propagate the unrescaled deviation $\delta\rho$ with $\Lio_+$ and rescale the resulting trace distances afterward.
The two procedures agree within $6\times10^{-10}$ in the rescaled distances at integer $\omega t$ up to 100.

At $\omega t=900$ the rescaled distances for $G$ and $R$ agree with half the trace norm of the rescaled Jordan contribution in Eq.~\eqref{eq:jordan-propagator} within $2\times10^{-10}$.
We locate the $G$--$R$ crossings using the rescaled curves.
Restoring the factor $e^{-\gamma_Et}$ gives crossing distances of $9.06\times10^{-28}$ at LEP1 and $1.88\times10^{-15}$ at LEP2.
For $F$ the rescaled third mode alone reproduces the rescaled distance within $2\times10^{-12}$ for integer $30\leq\omega t\leq200$.
At late times, numerical remnants of the slow block dominate the tiny signal for $F$ while remaining invisible on the linear scale of Fig.~\ref{fig:jordan-dynamics}(b,d).

For the comparison at finite precision at LEP1, we use a second state $G'$ on the $b=0$ circle,
\begin{equation*}
 \bm r_{G'}=(0.0284,-0.9643,-0.2634).
\end{equation*}
For the unrounded state, $|a_{G'}|=0.02288$ and $|b_{G'}|/\omega<10^{-12}$.
Its initial distance is $0.6631$, compared with $0.6540$ for $F$ and $0.5586$ for $R$.
The $G'$--$R$ crossing ($\omega t=12.07$, $D=0.087$) and the arrival times of $G'$, $F$, and $R$ at $\epsilon=10^{-4}$ agree to the quoted precision at cutoffs 10 and 12.
At $t=t_\epsilon^{G'}$ for this target, the sum $a_{G'}e^{\lambda_Et}R_0^{\rm J}+c_3^{G'}e^{\lambda_3t}R_3$ reproduces $\delta\rho_{G'}(t)$ to within $10^{-12}$ in trace norm at both cutoffs.

Table~\ref{tab:finite-target-states} specifies the three preparations in Fig.~\ref{fig:finite-time}.
At $\kappa_2/\omega=1.05$, the stationary population of $\ket{e,0}$ is $0.9615$ and the purity $\Tr(\rho_{\rm ss}^2)$ is $0.9975$.
The positive- and negative-$r_z$ solutions of Eq.~\eqref{eq:continuous-pair-branches} start at trace distances $0.061$ and $0.692$, respectively, compared with $0.566$ for the $-y$ reference.

We select $C$ and $G'$ by searching for early arrival at $\epsilon=10^{-4}$.
At $N_{\rm cut}=10$ we sample 1024 equally spaced angles on the $c_1=0$ and $b=0$ circles, respectively.
We require $D(0)>D_R(0)+0.01$.
We refine the search locally around the four eligible sampled angles with the earliest arrivals and around the angle corresponding to $F$.
To~enforce the constraint circle at each cutoff, we project the displacement of the full-precision Bloch vector from that cutoff's $\bm r_c$ onto the corresponding null space and rescale it to length $R_S$.
Applying the same projection to the rounded coordinates of $C$ in Table~\ref{tab:finite-target-states} recovers each unrounded component to within $4\times10^{-6}$ at both cutoffs.

For the three states in Table~\ref{tab:finite-target-states}, we check matrix-exponential propagation against direct integration of $-i[H,\rho]+\kappa_2\mathcal{D}[a^2]\rho$.
We use DOP853 with relative and absolute tolerances $10^{-10}$ and $10^{-12}$, respectively.
At both cutoffs 10 and 12, the two propagation methods agree within $2.2\times10^{-10}$ in trace distance at $\omega t=10,50,70$.
We locate crossings and arrivals by refining zeros of $D_C-D_F$ and $D_X-\epsilon$ ($X\in\{C,F,R\}$), respectively, using Brent's method with matrix exponentials.
For the continuous curve in Fig.~\ref{fig:finite-time}(d) we interpolate $\ln D_X(t)$ for $X=C,F$ on a time grid of spacing $\omega\Delta t=0.1$.
At $\epsilon=10^{-4}$, the arrival times agree between cutoffs 10 and 12 to within $2\times10^{-9}/\omega$.
Full positive-parity propagation gives crossing times of $9.91769/\omega$ and $59.0632/\omega$, with common distances $0.115906$ and $2.07331\times 10^{-5}$, respectively.

For all four states labeled $F$ in Table~\ref{tab:states} and for $F$ in Table~\ref{tab:finite-target-states}, the residual norm in Eq.~\eqref{eq:left-pair} is below $10^{-10}$.
At the five representative losses, $\lambda_3$ is a simple real eigenvalue.
The reference amplitudes in Fig.~\ref{fig:regime-dynamics} are $|c_1|=0.073$, $0.858$, and $0.222$ in order of increasing loss (for $R$, $R_x$, and $R$, respectively).
At $\kappa_2/\omega=1.05$, both $S$ and $C$ have $|c_1|<10^{-12}$.
The nonzero leading amplitudes in Tables~\ref{tab:states} and \ref{tab:finite-target-states} identify the asymptotic decay rates without relying on finite-time slopes.

For a surviving conjugate pair, removing the common exponential leaves a periodic Hermitian operator.
The two decay eigenoperators are linearly independent, and their coefficients have constant nonzero magnitudes after rescaling. The sum never vanishes, and continuity over one period gives a strictly positive lower bound on its trace norm.

\subsection{Two-mode reconstruction}\label{sec:plane}
The reconstruction in Sec.~\ref{sec:dynamics} involves two approximations.
Equation~\eqref{eq:trace-ratio} omits modes faster than the third.
Equation~\eqref{eq:cosine} also uses $\norm{A}_1/2=\norm{A}_F/\sqrt2$, which holds exactly for a traceless Hermitian operator $A$ supported on a two-dimensional Hilbert subspace.

To test the second approximation at $\kappa_2/\omega=1.05$, we choose Hermitian modes $R_2,R_3$ of unit Frobenius norm and let $\Pi_2$ project onto the subspace spanned by the two leading eigenvectors of $R_2^2+R_3^2$.
This subspace need not coincide with the span of the two bare preparation states.
For $j=2,3$, the relative residual $\norm{R_j-\Pi_2 R_j\Pi_2}_F/\norm{R_j}_F$ is $6.62\times10^{-6}$ at both $N_{\rm cut}=10$ and $12$.

We orthonormalize $R_2,R_3$ in the Hilbert--Schmidt inner product to obtain Hermitian directions $E_1,E_2$.
For $Z=\cos\varphi\,E_1+\sin\varphi\,E_2$, the largest observed $\big|\norm{Z}_1/2-1/\sqrt2\big|$ over 1440 equally spaced angles on $[0,2\pi)$ is $2.63\times10^{-9}$ at each cutoff.

For the signed contributions $A_j=c_j^C R_j$ ($j=2,3$), the Hilbert--Schmidt angle in Fig.~\ref{fig:finite-time}(b) satisfies
\begin{equation}
 \cos\alpha=\frac{\operatorname{Re}\Tr(A_2^\dagger A_3)}
 {\norm{A_2}_F\norm{A_3}_F}.
 \label{eq:angle}
\end{equation}
Including the mode amplitudes makes $\alpha$ independent of the sign or phase convention chosen for the eigenoperators.
With $B_3=c_3^F R_3$, the lengths relative to the third-mode contribution to $F$ are
\begin{equation}
 x(t)=\frac{\norm{A_2}_F}{\norm{B_3}_F}e^{(\gamma_3-\gamma_2)t},\quad
 y=\frac{\norm{A_3}_F}{\norm{B_3}_F}.
\end{equation}
On the grid $9\leq\omega t\leq65$ with spacing $\omega\Delta t=0.1$, the ratios in Eqs.~\eqref{eq:trace-ratio} and \eqref{eq:cosine} differ by less than $5\times10^{-9}$ at both cutoffs.
On the same grid, the two-mode trace-norm ratio in Eq.~\eqref{eq:trace-ratio} differs from the full positive-parity ratio $D_C(t)/D_F(t)$ by less than $5\times10^{-7}$ at both cutoffs.

Setting the ratio in Eq.~\eqref{eq:cosine} to unity gives
\begin{equation}
 x_\pm=-y\cos\alpha\pm\sqrt{1-y^2\sin^2\alpha}.
\end{equation}
The corresponding crossing times are
\begin{equation}
 t_\pm=\frac{\ln[x_\pm/x(0)]}{\gamma_3-\gamma_2}.
\end{equation}
For our parameters, both roots $x_\pm$ exceed $x(0)$, and the two crossings $t_1=t_-$ and $t_2=t_+$ lie within the checked window.
The minimum of Eq.~\eqref{eq:cosine} occurs at $x(t_{\min})=-y\cos\alpha$.

To check the predicted minimum independently of the time grid, we minimize $D_C/D_F$ over $40\leq\omega t\leq55$.
We evaluate the ratio by matrix exponentiation for the full dynamics and by Eq.~\eqref{eq:trace-ratio} for the two-mode reconstruction.
At both cutoffs the two calculations give the same minimum ratio, $0.6725$ at $\omega t_{\min}=48.52$, to the precision shown.
Since the trace-norm ratio in Eq.~\eqref{eq:trace-ratio} is convex in the strictly increasing weight $e^{(\gamma_3-\gamma_2)t}$, it can lie below unity on at most one time interval even without the cosine approximation.


\begin{thebibliography}{24}%
\makeatletter
\providecommand \@ifxundefined [1]{%
 \@ifx{#1\undefined}
}%
\providecommand \@ifnum [1]{%
 \ifnum #1\expandafter \@firstoftwo
 \else \expandafter \@secondoftwo
 \fi
}%
\providecommand \@ifx [1]{%
 \ifx #1\expandafter \@firstoftwo
 \else \expandafter \@secondoftwo
 \fi
}%
\providecommand \natexlab [1]{#1}%
\providecommand \enquote  [1]{``#1''}%
\providecommand \bibnamefont  [1]{#1}%
\providecommand \bibfnamefont [1]{#1}%
\providecommand \citenamefont [1]{#1}%
\providecommand \href@noop [0]{\@secondoftwo}%
\providecommand \href [0]{\begingroup \@sanitize@url \@href}%
\providecommand \@href[1]{\@@startlink{#1}\@@href}%
\providecommand \@@href[1]{\endgroup#1\@@endlink}%
\providecommand \@sanitize@url [0]{\catcode `\\12\catcode `\$12\catcode
  `\&12\catcode `\#12\catcode `\^12\catcode `\_12\catcode `\%12\relax}%
\providecommand \@@startlink[1]{}%
\providecommand \@@endlink[0]{}%
\providecommand \url  [0]{\begingroup\@sanitize@url \@url }%
\providecommand \@url [1]{\endgroup\@href {#1}{\urlprefix }}%
\providecommand \urlprefix  [0]{URL }%
\providecommand \Eprint [0]{\href }%
\providecommand \doibase [0]{https://doi.org/}%
\providecommand \selectlanguage [0]{\@gobble}%
\providecommand \bibinfo  [0]{\@secondoftwo}%
\providecommand \bibfield  [0]{\@secondoftwo}%
\providecommand \translation [1]{[#1]}%
\providecommand \BibitemOpen [0]{}%
\providecommand \bibitemStop [0]{}%
\providecommand \bibitemNoStop [0]{.\EOS\space}%
\providecommand \EOS [0]{\spacefactor3000\relax}%
\providecommand \BibitemShut  [1]{\csname bibitem#1\endcsname}%
\let\auto@bib@innerbib\@empty
\bibitem [{\citenamefont {Carollo}\ \emph {et~al.}(2021)\citenamefont
  {Carollo}, \citenamefont {Lasanta},\ and\ \citenamefont
  {Lesanovsky}}]{Carollo2021StrongQME}%
  \BibitemOpen
  \bibfield  {author} {\bibinfo {author} {\bibfnamefont {F.}~\bibnamefont
  {Carollo}}, \bibinfo {author} {\bibfnamefont {A.}~\bibnamefont {Lasanta}},\
  and\ \bibinfo {author} {\bibfnamefont {I.}~\bibnamefont {Lesanovsky}},\
  }\bibfield  {title} {\bibinfo {title} {Exponentially accelerated approach to
  stationarity in {Markovian} open quantum systems through the {Mpemba}
  effect},\ }\href {https://doi.org/10.1103/PhysRevLett.127.060401} {\bibfield
  {journal} {\bibinfo  {journal} {Phys. Rev. Lett.}\ }\textbf {\bibinfo
  {volume} {127}},\ \bibinfo {pages} {060401} (\bibinfo {year}
  {2021})}\BibitemShut {NoStop}%
\bibitem [{\citenamefont {Zhang}\ \emph {et~al.}(2025)\citenamefont {Zhang},
  \citenamefont {Xia}, \citenamefont {Wu}, \citenamefont {Chen}, \citenamefont
  {Zhang}, \citenamefont {Xie}, \citenamefont {Su}, \citenamefont {Wu},
  \citenamefont {Qiu}, \citenamefont {Chen}, \citenamefont {Li}, \citenamefont
  {Jing},\ and\ \citenamefont {Zhou}}]{Zhang2025StrongQME}%
  \BibitemOpen
  \bibfield  {author} {\bibinfo {author} {\bibfnamefont {J.}~\bibnamefont
  {Zhang}}, \bibinfo {author} {\bibfnamefont {G.}~\bibnamefont {Xia}}, \bibinfo
  {author} {\bibfnamefont {C.-W.}\ \bibnamefont {Wu}}, \bibinfo {author}
  {\bibfnamefont {T.}~\bibnamefont {Chen}}, \bibinfo {author} {\bibfnamefont
  {Q.}~\bibnamefont {Zhang}}, \bibinfo {author} {\bibfnamefont
  {Y.}~\bibnamefont {Xie}}, \bibinfo {author} {\bibfnamefont {W.-B.}\
  \bibnamefont {Su}}, \bibinfo {author} {\bibfnamefont {W.}~\bibnamefont {Wu}},
  \bibinfo {author} {\bibfnamefont {C.-W.}\ \bibnamefont {Qiu}}, \bibinfo
  {author} {\bibfnamefont {P.-X.}\ \bibnamefont {Chen}}, \bibinfo {author}
  {\bibfnamefont {W.}~\bibnamefont {Li}}, \bibinfo {author} {\bibfnamefont
  {H.}~\bibnamefont {Jing}},\ and\ \bibinfo {author} {\bibfnamefont {Y.-L.}\
  \bibnamefont {Zhou}},\ }\bibfield  {title} {\bibinfo {title} {Observation of
  quantum strong {Mpemba} effect},\ }\href
  {https://doi.org/10.1038/s41467-024-54303-0} {\bibfield  {journal} {\bibinfo
  {journal} {Nat. Commun.}\ }\textbf {\bibinfo {volume} {16}},\ \bibinfo
  {pages} {301} (\bibinfo {year} {2025})}\BibitemShut {NoStop}%
\bibitem [{\citenamefont {Moroder}\ \emph {et~al.}(2024)\citenamefont
  {Moroder}, \citenamefont {Culhane}, \citenamefont {Zawadzki},\ and\
  \citenamefont {Goold}}]{Moroder2024Thermodynamics}%
  \BibitemOpen
  \bibfield  {author} {\bibinfo {author} {\bibfnamefont {M.}~\bibnamefont
  {Moroder}}, \bibinfo {author} {\bibfnamefont {O.}~\bibnamefont {Culhane}},
  \bibinfo {author} {\bibfnamefont {K.}~\bibnamefont {Zawadzki}},\ and\
  \bibinfo {author} {\bibfnamefont {J.}~\bibnamefont {Goold}},\ }\bibfield
  {title} {\bibinfo {title} {Thermodynamics of the quantum {Mpemba} effect},\
  }\href {https://doi.org/10.1103/PhysRevLett.133.140404} {\bibfield  {journal}
  {\bibinfo  {journal} {Phys. Rev. Lett.}\ }\textbf {\bibinfo {volume} {133}},\
  \bibinfo {pages} {140404} (\bibinfo {year} {2024})}\BibitemShut {NoStop}%
\bibitem [{\citenamefont {Caldas}\ and\ \citenamefont
  {Pires}(2026)}]{Caldas2026}%
  \BibitemOpen
  \bibfield  {author} {\bibinfo {author} {\bibfnamefont {E.~L.}\ \bibnamefont
  {Caldas}}\ and\ \bibinfo {author} {\bibfnamefont {D.~P.}\ \bibnamefont
  {Pires}},\ }\bibfield  {title} {\bibinfo {title} {Exponentially accelerated
  relaxation and quantum {Mpemba} effect in open quantum systems},\ }\href
  {https://doi.org/10.1103/7gsd-21tb} {\bibfield  {journal} {\bibinfo
  {journal} {Phys. Rev. A}\ }\textbf {\bibinfo {volume} {114}},\ \bibinfo
  {pages} {012418} (\bibinfo {year} {2026})}\BibitemShut {NoStop}%
\bibitem [{\citenamefont {Hong}\ \emph {et~al.}(2026)\citenamefont {Hong},
  \citenamefont {Xu}, \citenamefont {Zhang}, \citenamefont {Ren},\ and\
  \citenamefont {Wang}}]{Hong2026GeometricSteering}%
  \BibitemOpen
  \bibfield  {author} {\bibinfo {author} {\bibfnamefont {Y.}~\bibnamefont
  {Hong}}, \bibinfo {author} {\bibfnamefont {L.}~\bibnamefont {Xu}}, \bibinfo
  {author} {\bibfnamefont {W.}~\bibnamefont {Zhang}}, \bibinfo {author}
  {\bibfnamefont {J.}~\bibnamefont {Ren}},\ and\ \bibinfo {author}
  {\bibfnamefont {J.}~\bibnamefont {Wang}},\ }\bibfield  {title} {\bibinfo
  {title} {Geometric mode steering of the quantum {Mpemba} effect},\ }\href
  {https://doi.org/10.1103/dw9y-yq31} {\bibfield  {journal} {\bibinfo
  {journal} {Phys. Rev. A}\ }\textbf {\bibinfo {volume} {114}},\ \bibinfo
  {pages} {052203} (\bibinfo {year} {2026})}\BibitemShut {NoStop}%
\bibitem [{\citenamefont {Minganti}\ \emph {et~al.}(2019)\citenamefont
  {Minganti}, \citenamefont {Miranowicz}, \citenamefont {Chhajlany},\ and\
  \citenamefont {Nori}}]{Minganti2019LEP}%
  \BibitemOpen
  \bibfield  {author} {\bibinfo {author} {\bibfnamefont {F.}~\bibnamefont
  {Minganti}}, \bibinfo {author} {\bibfnamefont {A.}~\bibnamefont
  {Miranowicz}}, \bibinfo {author} {\bibfnamefont {R.~W.}\ \bibnamefont
  {Chhajlany}},\ and\ \bibinfo {author} {\bibfnamefont {F.}~\bibnamefont
  {Nori}},\ }\bibfield  {title} {\bibinfo {title} {Quantum exceptional points
  of non-{Hermitian} {Hamiltonians} and {Liouvillians}: The effects of quantum
  jumps},\ }\href {https://doi.org/10.1103/PhysRevA.100.062131} {\bibfield
  {journal} {\bibinfo  {journal} {Phys. Rev. A}\ }\textbf {\bibinfo {volume}
  {100}},\ \bibinfo {pages} {062131} (\bibinfo {year} {2019})}\BibitemShut
  {NoStop}%
\bibitem [{\citenamefont {Ou}\ \emph {et~al.}(2021)\citenamefont {Ou},
  \citenamefont {Huang},\ and\ \citenamefont {Lee}}]{Ou2021RabiEP}%
  \BibitemOpen
  \bibfield  {author} {\bibinfo {author} {\bibfnamefont {X.}~\bibnamefont
  {Ou}}, \bibinfo {author} {\bibfnamefont {J.}~\bibnamefont {Huang}},\ and\
  \bibinfo {author} {\bibfnamefont {C.}~\bibnamefont {Lee}},\ }\bibfield
  {title} {\bibinfo {title} {Quantum exceptional points of non-{Hermitian}
  {Hamiltonian} and {Liouvillian} in dissipative quantum {Rabi} model},\ }\href
  {https://doi.org/10.1088/1674-1056/ac0349} {\bibfield  {journal} {\bibinfo
  {journal} {Chin. Phys. B}\ }\textbf {\bibinfo {volume} {30}},\ \bibinfo
  {pages} {110309} (\bibinfo {year} {2021})}\BibitemShut {NoStop}%
\bibitem [{\citenamefont {Lu}\ \emph {et~al.}(2023)\citenamefont {Lu},
  \citenamefont {Li}, \citenamefont {Shi}, \citenamefont {Fan}, \citenamefont
  {Mangazeev}, \citenamefont {Li},\ and\ \citenamefont
  {Batchelor}}]{Lu2023PTRabi}%
  \BibitemOpen
  \bibfield  {author} {\bibinfo {author} {\bibfnamefont {X.}~\bibnamefont
  {Lu}}, \bibinfo {author} {\bibfnamefont {H.}~\bibnamefont {Li}}, \bibinfo
  {author} {\bibfnamefont {J.-K.}\ \bibnamefont {Shi}}, \bibinfo {author}
  {\bibfnamefont {L.-B.}\ \bibnamefont {Fan}}, \bibinfo {author} {\bibfnamefont
  {V.}~\bibnamefont {Mangazeev}}, \bibinfo {author} {\bibfnamefont {Z.-M.}\
  \bibnamefont {Li}},\ and\ \bibinfo {author} {\bibfnamefont {M.~T.}\
  \bibnamefont {Batchelor}},\ }\bibfield  {title} {\bibinfo {title}
  {{$\mathcal{PT}$}-symmetric quantum {Rabi} model},\ }\href
  {https://doi.org/10.1103/PhysRevA.108.053712} {\bibfield  {journal} {\bibinfo
   {journal} {Phys. Rev. A}\ }\textbf {\bibinfo {volume} {108}},\ \bibinfo
  {pages} {053712} (\bibinfo {year} {2023})}\BibitemShut {NoStop}%
\bibitem [{\citenamefont {Zhou}\ \emph {et~al.}(2023)\citenamefont {Zhou},
  \citenamefont {Yu}, \citenamefont {Wu}, \citenamefont {Li}, \citenamefont
  {Zhang}, \citenamefont {Li},\ and\ \citenamefont
  {Chen}}]{Zhou2023LEPRelaxation}%
  \BibitemOpen
  \bibfield  {author} {\bibinfo {author} {\bibfnamefont {Y.-L.}\ \bibnamefont
  {Zhou}}, \bibinfo {author} {\bibfnamefont {X.-D.}\ \bibnamefont {Yu}},
  \bibinfo {author} {\bibfnamefont {C.-W.}\ \bibnamefont {Wu}}, \bibinfo
  {author} {\bibfnamefont {X.-Q.}\ \bibnamefont {Li}}, \bibinfo {author}
  {\bibfnamefont {J.}~\bibnamefont {Zhang}}, \bibinfo {author} {\bibfnamefont
  {W.}~\bibnamefont {Li}},\ and\ \bibinfo {author} {\bibfnamefont {P.-X.}\
  \bibnamefont {Chen}},\ }\bibfield  {title} {\bibinfo {title} {Accelerating
  relaxation through {Liouvillian} exceptional point},\ }\href
  {https://doi.org/10.1103/PhysRevResearch.5.043036} {\bibfield  {journal}
  {\bibinfo  {journal} {Phys. Rev. Research}\ }\textbf {\bibinfo {volume}
  {5}},\ \bibinfo {pages} {043036} (\bibinfo {year} {2023})}\BibitemShut
  {NoStop}%
\bibitem [{\citenamefont {Li}\ \emph {et~al.}(2024)\citenamefont {Li},
  \citenamefont {Shi}, \citenamefont {Fan}, \citenamefont {Li},\ and\
  \citenamefont {Shu}}]{Li2024ARM2ph}%
  \BibitemOpen
  \bibfield  {author} {\bibinfo {author} {\bibfnamefont {H.}~\bibnamefont
  {Li}}, \bibinfo {author} {\bibfnamefont {J.-K.}\ \bibnamefont {Shi}},
  \bibinfo {author} {\bibfnamefont {L.-B.}\ \bibnamefont {Fan}}, \bibinfo
  {author} {\bibfnamefont {Z.-M.}\ \bibnamefont {Li}},\ and\ \bibinfo {author}
  {\bibfnamefont {C.-C.}\ \bibnamefont {Shu}},\ }\bibfield  {title} {\bibinfo
  {title} {Anisotropic {Rabi} model with two-photon relaxation},\ }\href
  {https://doi.org/10.1103/PhysRevA.110.023708} {\bibfield  {journal} {\bibinfo
   {journal} {Phys. Rev. A}\ }\textbf {\bibinfo {volume} {110}},\ \bibinfo
  {pages} {023708} (\bibinfo {year} {2024})}\BibitemShut {NoStop}%
\bibitem [{\citenamefont {Malekakhlagh}\ and\ \citenamefont
  {Rodriguez}(2019)}]{Malekakhlagh2019QRM2ph}%
  \BibitemOpen
  \bibfield  {author} {\bibinfo {author} {\bibfnamefont {M.}~\bibnamefont
  {Malekakhlagh}}\ and\ \bibinfo {author} {\bibfnamefont {A.~W.}\ \bibnamefont
  {Rodriguez}},\ }\bibfield  {title} {\bibinfo {title} {Quantum {Rabi} model
  with two-photon relaxation},\ }\href
  {https://doi.org/10.1103/PhysRevLett.122.043601} {\bibfield  {journal}
  {\bibinfo  {journal} {Phys. Rev. Lett.}\ }\textbf {\bibinfo {volume} {122}},\
  \bibinfo {pages} {043601} (\bibinfo {year} {2019})}\BibitemShut {NoStop}%
\bibitem [{\citenamefont {Khandelwal}\ \emph {et~al.}(2021)\citenamefont
  {Khandelwal}, \citenamefont {Brunner},\ and\ \citenamefont
  {Haack}}]{Khandelwal2021LEP}%
  \BibitemOpen
  \bibfield  {author} {\bibinfo {author} {\bibfnamefont {S.}~\bibnamefont
  {Khandelwal}}, \bibinfo {author} {\bibfnamefont {N.}~\bibnamefont
  {Brunner}},\ and\ \bibinfo {author} {\bibfnamefont {G.}~\bibnamefont
  {Haack}},\ }\bibfield  {title} {\bibinfo {title} {Signatures of {Liouvillian}
  exceptional points in a quantum thermal machine},\ }\href
  {https://doi.org/10.1103/PRXQuantum.2.040346} {\bibfield  {journal} {\bibinfo
   {journal} {PRX Quantum}\ }\textbf {\bibinfo {volume} {2}},\ \bibinfo {pages}
  {040346} (\bibinfo {year} {2021})}\BibitemShut {NoStop}%
\bibitem [{\citenamefont {Chatterjee}\ \emph {et~al.}(2024)\citenamefont
  {Chatterjee}, \citenamefont {Takada},\ and\ \citenamefont
  {Hayakawa}}]{Chatterjee2024MultipleQME}%
  \BibitemOpen
  \bibfield  {author} {\bibinfo {author} {\bibfnamefont {A.~K.}\ \bibnamefont
  {Chatterjee}}, \bibinfo {author} {\bibfnamefont {S.}~\bibnamefont {Takada}},\
  and\ \bibinfo {author} {\bibfnamefont {H.}~\bibnamefont {Hayakawa}},\
  }\bibfield  {title} {\bibinfo {title} {Multiple quantum {Mpemba} effect:
  Exceptional points and oscillations},\ }\href
  {https://doi.org/10.1103/PhysRevA.110.022213} {\bibfield  {journal} {\bibinfo
   {journal} {Phys. Rev. A}\ }\textbf {\bibinfo {volume} {110}},\ \bibinfo
  {pages} {022213} (\bibinfo {year} {2024})}\BibitemShut {NoStop}%
\bibitem [{\citenamefont {Xia}\ \emph {et~al.}(2026)\citenamefont {Xia},
  \citenamefont {Zheng}, \citenamefont {Huang}, \citenamefont {Wu},
  \citenamefont {Xie}, \citenamefont {Chen}, \citenamefont {Wu}, \citenamefont
  {Li}, \citenamefont {Jing}, \citenamefont {Zhang}, \citenamefont {Zhou},\
  and\ \citenamefont {Chen}}]{Xia2026MultiMpemba}%
  \BibitemOpen
  \bibfield  {author} {\bibinfo {author} {\bibfnamefont {G.}~\bibnamefont
  {Xia}}, \bibinfo {author} {\bibfnamefont {Y.-J.}\ \bibnamefont {Zheng}},
  \bibinfo {author} {\bibfnamefont {J.}~\bibnamefont {Huang}}, \bibinfo
  {author} {\bibfnamefont {C.-W.}\ \bibnamefont {Wu}}, \bibinfo {author}
  {\bibfnamefont {Y.}~\bibnamefont {Xie}}, \bibinfo {author} {\bibfnamefont
  {T.}~\bibnamefont {Chen}}, \bibinfo {author} {\bibfnamefont {W.}~\bibnamefont
  {Wu}}, \bibinfo {author} {\bibfnamefont {W.}~\bibnamefont {Li}}, \bibinfo
  {author} {\bibfnamefont {H.}~\bibnamefont {Jing}}, \bibinfo {author}
  {\bibfnamefont {J.}~\bibnamefont {Zhang}}, \bibinfo {author} {\bibfnamefont
  {Y.-L.}\ \bibnamefont {Zhou}},\ and\ \bibinfo {author} {\bibfnamefont
  {P.-X.}\ \bibnamefont {Chen}},\ }\href@noop {} {\bibinfo {title} {Observation
  of quantum multi-{Mpemba} effect in a trapped-ion system}} (\bibinfo {year}
  {2026}),\ \Eprint {https://arxiv.org/abs/2604.21320} {arXiv:2604.21320
  [quant-ph]} \BibitemShut {NoStop}%
\bibitem [{\citenamefont {Xie}\ \emph {et~al.}(2014)\citenamefont {Xie},
  \citenamefont {Cui}, \citenamefont {Cao}, \citenamefont {Amico},\ and\
  \citenamefont {Fan}}]{Xie2014ARM}%
  \BibitemOpen
  \bibfield  {author} {\bibinfo {author} {\bibfnamefont {Q.-T.}\ \bibnamefont
  {Xie}}, \bibinfo {author} {\bibfnamefont {S.}~\bibnamefont {Cui}}, \bibinfo
  {author} {\bibfnamefont {J.-P.}\ \bibnamefont {Cao}}, \bibinfo {author}
  {\bibfnamefont {L.}~\bibnamefont {Amico}},\ and\ \bibinfo {author}
  {\bibfnamefont {H.}~\bibnamefont {Fan}},\ }\bibfield  {title} {\bibinfo
  {title} {Anisotropic {Rabi} model},\ }\href
  {https://doi.org/10.1103/PhysRevX.4.021046} {\bibfield  {journal} {\bibinfo
  {journal} {Phys. Rev. X}\ }\textbf {\bibinfo {volume} {4}},\ \bibinfo {pages}
  {021046} (\bibinfo {year} {2014})}\BibitemShut {NoStop}%
\bibitem [{\citenamefont {Li}\ \emph {et~al.}(2026{\natexlab{a}})\citenamefont
  {Li}, \citenamefont {Gao}, \citenamefont {Liu}, \citenamefont {Li},\ and\
  \citenamefont {Batchelor}}]{Li2026ChaosARM}%
  \BibitemOpen
  \bibfield  {author} {\bibinfo {author} {\bibfnamefont {L.-J.}\ \bibnamefont
  {Li}}, \bibinfo {author} {\bibfnamefont {L.-L.}\ \bibnamefont {Gao}},
  \bibinfo {author} {\bibfnamefont {Z.-C.}\ \bibnamefont {Liu}}, \bibinfo
  {author} {\bibfnamefont {Z.-M.}\ \bibnamefont {Li}},\ and\ \bibinfo {author}
  {\bibfnamefont {M.~T.}\ \bibnamefont {Batchelor}},\ }\href@noop {} {\bibinfo
  {title} {Chaos and scrambling in anisotropic {Dicke} and {Rabi} models}}
  (\bibinfo {year} {2026}{\natexlab{a}}),\ \Eprint
  {https://arxiv.org/abs/2610.28415} {arXiv:2610.28415 [quant-ph]} \BibitemShut
  {NoStop}%
\bibitem [{\citenamefont {Lindblad}(1976)}]{Lindblad1976}%
  \BibitemOpen
  \bibfield  {author} {\bibinfo {author} {\bibfnamefont {G.}~\bibnamefont
  {Lindblad}},\ }\bibfield  {title} {\bibinfo {title} {On the generators of
  quantum dynamical semigroups},\ }\href {https://doi.org/10.1007/BF01608499}
  {\bibfield  {journal} {\bibinfo  {journal} {Commun. Math. Phys.}\ }\textbf
  {\bibinfo {volume} {48}},\ \bibinfo {pages} {119} (\bibinfo {year}
  {1976})}\BibitemShut {NoStop}%
\bibitem [{\citenamefont {Gorini}\ \emph {et~al.}(1976)\citenamefont {Gorini},
  \citenamefont {Kossakowski},\ and\ \citenamefont {Sudarshan}}]{Gorini1976}%
  \BibitemOpen
  \bibfield  {author} {\bibinfo {author} {\bibfnamefont {V.}~\bibnamefont
  {Gorini}}, \bibinfo {author} {\bibfnamefont {A.}~\bibnamefont
  {Kossakowski}},\ and\ \bibinfo {author} {\bibfnamefont {E.~C.~G.}\
  \bibnamefont {Sudarshan}},\ }\bibfield  {title} {\bibinfo {title} {Completely
  positive dynamical semigroups of $n$-level systems},\ }\href
  {https://doi.org/10.1063/1.522979} {\bibfield  {journal} {\bibinfo  {journal}
  {J. Math. Phys.}\ }\textbf {\bibinfo {volume} {17}},\ \bibinfo {pages} {821}
  (\bibinfo {year} {1976})}\BibitemShut {NoStop}%
\bibitem [{\citenamefont {Leghtas}\ \emph {et~al.}(2015)\citenamefont
  {Leghtas}, \citenamefont {Touzard}, \citenamefont {Pop}, \citenamefont {Kou},
  \citenamefont {Vlastakis}, \citenamefont {Petrenko}, \citenamefont {Sliwa},
  \citenamefont {Narla}, \citenamefont {Shankar}, \citenamefont {Hatridge},
  \citenamefont {Reagor}, \citenamefont {Frunzio}, \citenamefont {Schoelkopf},
  \citenamefont {Mirrahimi},\ and\ \citenamefont
  {Devoret}}]{Leghtas2015TwoPhotonLoss}%
  \BibitemOpen
  \bibfield  {author} {\bibinfo {author} {\bibfnamefont {Z.}~\bibnamefont
  {Leghtas}}, \bibinfo {author} {\bibfnamefont {S.}~\bibnamefont {Touzard}},
  \bibinfo {author} {\bibfnamefont {I.~M.}\ \bibnamefont {Pop}}, \bibinfo
  {author} {\bibfnamefont {A.}~\bibnamefont {Kou}}, \bibinfo {author}
  {\bibfnamefont {B.}~\bibnamefont {Vlastakis}}, \bibinfo {author}
  {\bibfnamefont {A.}~\bibnamefont {Petrenko}}, \bibinfo {author}
  {\bibfnamefont {K.~M.}\ \bibnamefont {Sliwa}}, \bibinfo {author}
  {\bibfnamefont {A.}~\bibnamefont {Narla}}, \bibinfo {author} {\bibfnamefont
  {S.}~\bibnamefont {Shankar}}, \bibinfo {author} {\bibfnamefont {M.~J.}\
  \bibnamefont {Hatridge}}, \bibinfo {author} {\bibfnamefont {M.}~\bibnamefont
  {Reagor}}, \bibinfo {author} {\bibfnamefont {L.}~\bibnamefont {Frunzio}},
  \bibinfo {author} {\bibfnamefont {R.~J.}\ \bibnamefont {Schoelkopf}},
  \bibinfo {author} {\bibfnamefont {M.}~\bibnamefont {Mirrahimi}},\ and\
  \bibinfo {author} {\bibfnamefont {M.~H.}\ \bibnamefont {Devoret}},\
  }\bibfield  {title} {\bibinfo {title} {Confining the state of light to a
  quantum manifold by engineered two-photon loss},\ }\href
  {https://doi.org/10.1126/science.aaa2085} {\bibfield  {journal} {\bibinfo
  {journal} {Science}\ }\textbf {\bibinfo {volume} {347}},\ \bibinfo {pages}
  {853} (\bibinfo {year} {2015})}\BibitemShut {NoStop}%
\bibitem [{\citenamefont {Bu{\v c}a}\ and\ \citenamefont
  {Prosen}(2012)}]{Buca2012StrongSymmetry}%
  \BibitemOpen
  \bibfield  {author} {\bibinfo {author} {\bibfnamefont {B.}~\bibnamefont
  {Bu{\v c}a}}\ and\ \bibinfo {author} {\bibfnamefont {T.}~\bibnamefont
  {Prosen}},\ }\bibfield  {title} {\bibinfo {title} {A note on symmetry
  reductions of the {Lindblad} equation: Transport in constrained open spin
  chains},\ }\href {https://doi.org/10.1088/1367-2630/14/7/073007} {\bibfield
  {journal} {\bibinfo  {journal} {New J. Phys.}\ }\textbf {\bibinfo {volume}
  {14}},\ \bibinfo {pages} {073007} (\bibinfo {year} {2012})}\BibitemShut
  {NoStop}%
\bibitem [{\citenamefont {Yan}\ \emph {et~al.}(2026)\citenamefont {Yan},
  \citenamefont {Zhang}, \citenamefont {Xia}, \citenamefont {Fan},\ and\
  \citenamefont {Man}}]{Yan2026NonreciprocalQME}%
  \BibitemOpen
  \bibfield  {author} {\bibinfo {author} {\bibfnamefont {W.-B.}\ \bibnamefont
  {Yan}}, \bibinfo {author} {\bibfnamefont {Y.-J.}\ \bibnamefont {Zhang}},
  \bibinfo {author} {\bibfnamefont {Y.-J.}\ \bibnamefont {Xia}}, \bibinfo
  {author} {\bibfnamefont {H.}~\bibnamefont {Fan}},\ and\ \bibinfo {author}
  {\bibfnamefont {Z.-X.}\ \bibnamefont {Man}},\ }\href@noop {} {\bibinfo
  {title} {Nonreciprocal quantum {Mpemba} effect}} (\bibinfo {year} {2026}),\
  \Eprint {https://arxiv.org/abs/2607.12966} {arXiv:2607.12966 [quant-ph]}
  \BibitemShut {NoStop}%
\bibitem [{\citenamefont {Li}\ \emph {et~al.}(2026{\natexlab{b}})\citenamefont
  {Li}, \citenamefont {Li}, \citenamefont {Sierra},\ and\ \citenamefont
  {Batchelor}}]{Li2026LevelStatistics}%
  \BibitemOpen
  \bibfield  {author} {\bibinfo {author} {\bibfnamefont {Z.-M.}\ \bibnamefont
  {Li}}, \bibinfo {author} {\bibfnamefont {L.-J.}\ \bibnamefont {Li}}, \bibinfo
  {author} {\bibfnamefont {G.}~\bibnamefont {Sierra}},\ and\ \bibinfo {author}
  {\bibfnamefont {M.~T.}\ \bibnamefont {Batchelor}},\ }\bibfield  {title}
  {\bibinfo {title} {Analytic level statistics of the quantum {Rabi} model},\
  }\href {https://doi.org/10.1088/1751-8121/aebd29} {\bibfield  {journal}
  {\bibinfo  {journal} {J. Phys. A: Math. Theor.}\ }\textbf {\bibinfo {volume}
  {59}},\ \bibinfo {pages} {465301} (\bibinfo {year}
  {2026}{\natexlab{b}})}\BibitemShut {NoStop}%
\bibitem [{\citenamefont {Zhou}\ \emph {et~al.}(2026)\citenamefont {Zhou},
  \citenamefont {Xu}, \citenamefont {Xiao}, \citenamefont {Gao}, \citenamefont
  {Li}, \citenamefont {Li},\ and\ \citenamefont {Shu}}]{Zhou2026OpenBatteries}%
  \BibitemOpen
  \bibfield  {author} {\bibinfo {author} {\bibfnamefont {A.-L.}\ \bibnamefont
  {Zhou}}, \bibinfo {author} {\bibfnamefont {N.}~\bibnamefont {Xu}}, \bibinfo
  {author} {\bibfnamefont {Y.-W.}\ \bibnamefont {Xiao}}, \bibinfo {author}
  {\bibfnamefont {L.-L.}\ \bibnamefont {Gao}}, \bibinfo {author} {\bibfnamefont
  {L.-J.}\ \bibnamefont {Li}}, \bibinfo {author} {\bibfnamefont {Z.-M.}\
  \bibnamefont {Li}},\ and\ \bibinfo {author} {\bibfnamefont {C.-C.}\
  \bibnamefont {Shu}},\ }\bibfield  {title} {\bibinfo {title} {Enhanced
  charging in open {Rabi} and {Dicke} quantum batteries},\ }\href
  {https://doi.org/10.1103/3tmw-cc5t} {\bibfield  {journal} {\bibinfo
  {journal} {Phys. Rev. A}\ }\textbf {\bibinfo {volume} {114}},\ \bibinfo
  {pages} {043701} (\bibinfo {year} {2026})}\BibitemShut {NoStop}%
\bibitem [{\citenamefont {Reiter}\ and\ \citenamefont
  {S{\o}rensen}(2012)}]{Reiter2012EffectiveOperators}%
  \BibitemOpen
  \bibfield  {author} {\bibinfo {author} {\bibfnamefont {F.}~\bibnamefont
  {Reiter}}\ and\ \bibinfo {author} {\bibfnamefont {A.~S.}\ \bibnamefont
  {S{\o}rensen}},\ }\bibfield  {title} {\bibinfo {title} {Effective operator
  formalism for open quantum systems},\ }\href
  {https://doi.org/10.1103/PhysRevA.85.032111} {\bibfield  {journal} {\bibinfo
  {journal} {Phys. Rev. A}\ }\textbf {\bibinfo {volume} {85}},\ \bibinfo
  {pages} {032111} (\bibinfo {year} {2012})}\BibitemShut {NoStop}%
\end{thebibliography}
\end{document}